\documentclass{article}
\usepackage{arxiv}
\usepackage[utf8]{inputenc}
\usepackage[T1]{fontenc}
\usepackage{newtxtext}
\usepackage{amsmath}
\usepackage{newtxmath}
\usepackage{graphicx}
\usepackage{float}
\usepackage{array}
\usepackage{booktabs}
\usepackage{makecell}
\usepackage{caption}
\usepackage[numbers,sort&compress]{natbib}
\usepackage{xurl}
\usepackage[colorlinks=true,allcolors=blue]{hyperref}
\usepackage{doi}
\hypersetup{pdftitle={Data-Driven Sizing and Network Feasibility of Electric Regional Aircraft},
  pdfauthor={Santhosh Kumar, Avijit Chatterjee, Hemendra Arya}}
\graphicspath{{figures/}}
\title{Data-Driven Sizing and Network Feasibility of Electric Regional Aircraft}
\renewcommand{\shorttitle}{Sizing and Network Feasibility of Electric Regional Aircraft}
\date{}

\author{%
  Santhosh Kumar\thanks{Corresponding author} \\
  \small Department of Aerospace Engineering\\
  \small Indian Institute of Technology Bombay\\
  \small Powai, Mumbai 400076, India\\
  \small\texttt{santhosh.aero311@gmail.com}
  \And
  Avijit Chatterjee \\
  \small Department of Aerospace Engineering\\
  \small Indian Institute of Technology Bombay\\
  \small Powai, Mumbai 400076, India\\
  \small\texttt{avijit@aero.iitb.ac.in}
  \And
  Hemendra Arya \\
  \small Department of Aerospace Engineering\\
  \small Indian Institute of Technology Bombay\\
  \small Powai, Mumbai 400076, India\\
  \small\texttt{arya@aero.iitb.ac.in}
}

\begin{document}
\maketitle

\begin{abstract}
Electric propulsion could reduce the environmental impact of short-haul air transport, but the low specific energy of current batteries remains the main obstacle to fully electric aircraft. This study examines how far battery-electric regional aircraft could serve Indian short-haul routes. We use 800 Automatic Dependent Surveillance--Broadcast (ADS-B) flight records from FlightRadar24 to model climb, cruise, and descent duration, cruise altitude, and rate of climb as functions of flight distance. These models give an operational mission for the ATR~72-600, which is compared with its reference mission in conventional and retrofit sizing. The ATR~72-600 and the Dornier~228 are then resized for their reference missions at the cruise range that maximizes the product of range and payload fraction. At a battery specific energy of 715~Wh/kg, an optimistic projection for around 2040, this range is about 549~km for the ATR~72-600 and 404~km for the Dornier~228, and the maximum take-off mass is about 76\% and 45\% higher than that of the conventional aircraft. With climb and descent included, the two aircraft can fly about 758~km and 477~km. Indian domestic routes shorter than 700~km make up 49\% of all routes and carry 36\% of the passengers, so many regional routes are within reach.
\end{abstract}


\section*{Nomenclature}
{\renewcommand{\arraystretch}{0.95}\fontsize{8.7}{10.6}\selectfont
\noindent\begin{tabular}{@{}p{2.15cm}@{=\hspace{0.9em}}>{\raggedright\arraybackslash}p{5.3cm}@{\hspace{0.3cm}}p{2.15cm}@{=\hspace{0.9em}}>{\raggedright\arraybackslash}p{5.3cm}@{}}
$AR$ & aspect ratio [-] & $P_{\rm cr}$ & cruise power requirement [kW] \\
$C$ & battery discharge rate [1/h] & $P_{\rm mot}^*$ & motor specific power [kW/kg] \\
$C_{D_0}$ & zero-lift drag coefficient [-] & $P_{\rm peak}$ & peak shaft power demand [kW] \\
$C_L$ & lift coefficient [-] & $P_{\rm req,i}$ & power required in mission segment $i$ [kW] \\
$C_{L_{\rm max}}$ & maximum lift coefficient [-] & $P_{\rm sh}$ & shaft power [kW] \\
$e$ & Oswald efficiency factor [-] & $R$ or $R_{\rm cruise}$ & cruise range [km] \\
$E_{\rm bat}^*$ & battery specific energy [Wh/kg] & $R_{\rm opt}$ & optimal range [km] \\
$E_{\rm cruise}$ & cruise energy requirement [Wh] & $ROC$ & rate of climb [m/s] \\
$E_{\rm mission}$ & mission energy requirement [Wh] & $s$ & total flight distance [km] \\
$E_{\rm nc}$ & non-cruise energy requirement [Wh] & $S$ & wing reference area [m$^2$] \\
$E_{\rm total}$ & total battery energy [Wh] & $SFC$ & brake specific fuel consumption [lb/hp-hr] \\
$f_{\rm empty}$ & structural empty mass fraction [-] & $SOC$ & state-of-charge (usable fraction) [-] \\
$f_{\rm OEM}$ & operating empty mass fraction [-] & $S_{TO}$ & take-off field length [m] \\
$f_p$ & payload fraction [-] & $t,\; t_i$ & mission segment duration [s] \\
$f_{\rm PT}$ & power train fraction [-] & $T_{\rm climb}$ & climb duration [s] \\
$H_{\rm cruise}$ & cruise altitude [m] & $T_{\rm cruise}$ & cruise duration [s] \\
$MTOM$ or $W_{TO}$ & maximum take-off mass [kg] & $T_{\rm descent}$ & descent duration [s] \\
$P_{\rm bat}^*$ & battery specific power [kW/kg] & $V_{\rm climb}$ & climb velocity [m/s] \\
$P_{\rm cons}$ & constraint power [kW] & $V_{\rm cr}$ & cruise velocity [m/s] \\
\end{tabular}\par
\vspace{0pt plus 4pt}
\noindent\begin{tabular}{@{}p{2.15cm}@{=\hspace{0.9em}}>{\raggedright\arraybackslash}p{5.3cm}@{\hspace{0.3cm}}p{2.15cm}@{=\hspace{0.9em}}>{\raggedright\arraybackslash}p{5.3cm}@{}}
$V_{\rm descent}$ & descent speed [m/s] & $W_{\rm mot}$ & motor mass [kg] \\
$V_{\rm takeoff}$ & take-off speed [m/s] & $W_{\rm OEM}$ & operating empty mass [kg] \\
$V_S$ & stall speed [m/s] & $W_{\rm p}$ & payload mass [kg] \\
$W_{\rm bat}$ & battery mass [kg] & $W_{\rm PT}$ & power train mass [kg] \\
$W_{\rm e}$ & structural empty mass [kg] & $\varepsilon$ & convergence tolerance [-] \\
$W_f$ & fuel mass [kg] & $\eta_p$ & propulsive efficiency [-] \\
\end{tabular}\par
\medskip
\noindent\textbf{Acronyms and Abbreviations}\par\nopagebreak\smallskip
\noindent\begin{tabular}{@{}p{1.2cm}@{=\hspace{0.9em}}>{\raggedright\arraybackslash}p{6.25cm}@{\hspace{0.3cm}}p{1.2cm}@{=\hspace{0.9em}}>{\raggedright\arraybackslash}p{6.25cm}@{}}
AAI & Airports Authority of India & DGCA & Directorate General of Civil Aviation (India) \\
ADS-B & Automatic Dependent Surveillance-Broadcast & FR24 & FlightRadar24 \\
ATC & Air Traffic Control & IEA & International Energy Agency \\
CAGR & compound annual growth rate & NO$_x$ & Nitrogen oxides \\
CO$_2$ & Carbon dioxide & RPK & revenue passenger kilometers \\
\end{tabular}\par
}

\section{Introduction}\label{sec:intro}

Aviation is under growing pressure to cut its emissions. According to the International Energy Agency (IEA), it emitted approximately 950 million tonnes of CO$_2$ in 2023, nearly 2.5\% of global energy-related carbon emissions~\cite{iea2025aviation,iea2023co2,LEE2021117834}, and its emissions grew by about 5.5\% in 2024~\cite{iea2025ger}. Demand is still rising. Global air passenger traffic reached around 9 trillion revenue passenger kilometers (RPK) in 2024 and is expected to more than double by 2050, to 20.8 trillion RPK in a mid-range scenario with a compound annual growth rate (CAGR) of 3.1\%~\cite{iata2026outlook}. Programs such as the European Commission's Flightpath 2050 and NASA's N+3 have set ambitious targets for CO$_2$, NO$_x$, and aircraft noise~\cite{flightpath2050,nasa202x_n3x,nlr2021}.

Battery-electric propulsion is one of the most promising ways to reduce this impact. Electric motors are far more efficient than thermal engines and more reliable. They need less maintenance, make less noise and vibration, and release no CO$_2$, NO$_x$, or particulates in flight~\cite{adugyamfi2022,icct2022regional}. The difficulty is energy storage. Jet A-1 fuel holds approximately 10--12~kWh/kg, whereas present aviation-grade lithium-ion battery packs typically provide only 160--250~Wh/kg~\cite{pattanayak2025battery}. The battery is therefore heavy and takes away payload or range, and unlike fuel it does not become lighter during the flight. Aircraft mass, power demand, and mission energy are thus closely linked, and the result of a sizing study depends strongly on the battery and on the mission that is assumed~\cite{pattanayak2025battery,helmchen2025designspace}.

Regional and short-haul flights are widely seen as the place to start. They need less stored energy and are flown frequently, which suits the limits of battery technology~\cite{fan2026empowering,baerheim2023,deutsche2025}. Regional aircraft also typically fly missions below 700~km, so the technology does not have to improve as much as it would for larger commercial aircraft. Hybrid-electric propulsion, which combines batteries with a combustion engine, has been proposed as an intermediate step. However, carrying two propulsion systems adds complexity, and the emission savings are limited by the share of energy still taken from fuel~\cite{devries2023overwing,morenobravo2020hybrid,aidam2026retrofit,kusmierek2023hybrid,yu2025hybrid}. Fully electric aircraft have a simpler propulsion system and no in-flight emissions, but their range and payload depend entirely on the battery. This study considers only the fully electric option.

India is a useful case for such a study. The government's regional connectivity scheme, UDAN (Ude Desh ka Aam Nagrik), was launched in 2016 and extended in March 2026 with a budget of Rs.~28,840 crore (approximately 3~billion USD) until 2035--36. By March 2026, it had brought 663 routes into operation, serving 95 airports, heliports, and water aerodromes. The number of operational airports in India has grown from 74 in 2014 to 165 in July 2026. The focus of the scheme is on smaller cities and underserved routes. Together with the country's dense short-haul network, this makes India a good place to test what electric commuter and regional aircraft could do~\cite{pib2026udan,pib2026network,moca2026}.

Judging electric aircraft in such a network requires a realistic mission model. Many studies assume a simplified mission in which climb duration, cruise altitude, descent profile, and rate of climb are constant, although all of them change with route distance and operating practice. Because the battery is sized by the mission energy, these assumptions carry over to the estimated battery mass, payload, and range. This is why we build the mission model from recorded flights.

Two turboprop aircraft are considered, which together cover a broad range of Indian regional aviation. The larger one is the ATR~72\nobreakdash-600, with 70--78 seats, a maximum take-off mass (MTOM) of approximately 23,000~kg, and a design range of about 1,370~km~\cite{atr72600}. The smaller one is the Dornier~228, which is also built in India. It has 17--19 seats, an MTOM of approximately 6,400~kg, and a payload of around 1,960~kg, and its short-field performance suits remote and high-elevation operations such as those in the northeastern regions of India~\cite{ruag2015dornier}.

The sizing of electric aircraft has been studied widely~\cite{riboldi2016,finger2019initial,helmchen2025designspace}. Finger et al.~\cite{finger2022cross} compared independently developed hybrid-electric sizing methods, with the Dornier~228 as the baseline aircraft, and found close agreement between them. We use their results to check our sizing framework. B{\ae}rheim et al.~\cite{baerheim2023} studied battery-powered regional flights in Norway, and Anker et al.~\cite{anker2025} derived mission profiles for commuter aircraft from recorded flight data. For hybrid-electric aircraft, Palaia and Abu Salem~\cite{palaia2023mission} compared design and off-design missions, Bonnin and Hoogreef~\cite{bonnin2025offdesign} showed that off-design performance is sensitive to the mission chosen for the design, and Hoogreef et al.~\cite{hoogreef2023coupled} coupled aircraft design with airline planning. The range obtained from sizing is, however, seldom compared with the routes that passengers actually fly. To our knowledge, optimum range, mission profiles from ADS-B data, and route-level feasibility have not been examined together for the Indian short-haul network.

This paper brings the three together. We first use 800 FlightRadar24 ADS-B records of Indian regional flights between August 2025 and January 2026 to model climb, cruise, descent, cruise altitude, and rate of climb as functions of mission distance. The models give an operational short-haul mission for the ATR~72\nobreakdash-600, which is compared with the reference mission of the aircraft in conventional sizing and in electric retrofit sizing. We then find the range that maximizes the payload--range product for the ATR and the Dornier~228, and resize both aircraft at that range. These steps and the network analysis use the reference missions of the two aircraft instead of the ADS-B mission, so that both are treated in the same way. Finally, airport and passenger data show which Indian domestic routes lie within range of the resized aircraft. The sizing is at the preliminary design level. It is meant to show trends and to compare the two aircraft, not to support certification.

The paper is organized as follows. Section~\ref{sec:flight_data} presents the flight data and the mission models, and Section~\ref{sec:conventional} the conventional baseline aircraft. Section~\ref{sec:methodology} describes the electric sizing framework. It is applied to retrofitted aircraft in Section~\ref{sec:retrofit}, used to find the optimum range in Section~\ref{sec:optimum_analysis}, and used to resize the aircraft with projected 2040 technology in Section~\ref{sec:resizing_at_optimal_range}. Section~\ref{sec:Network_feasibility} compares the results with the Indian network, and Section~\ref{sec:conclusion} gives the conclusions.

\section{Operational Flight Data Analysis}\label{sec:flight_data}

\begin{figure}[!htb]
\centering
\begin{minipage}{0.49\textwidth}
  \centering
  \includegraphics[width=\textwidth]{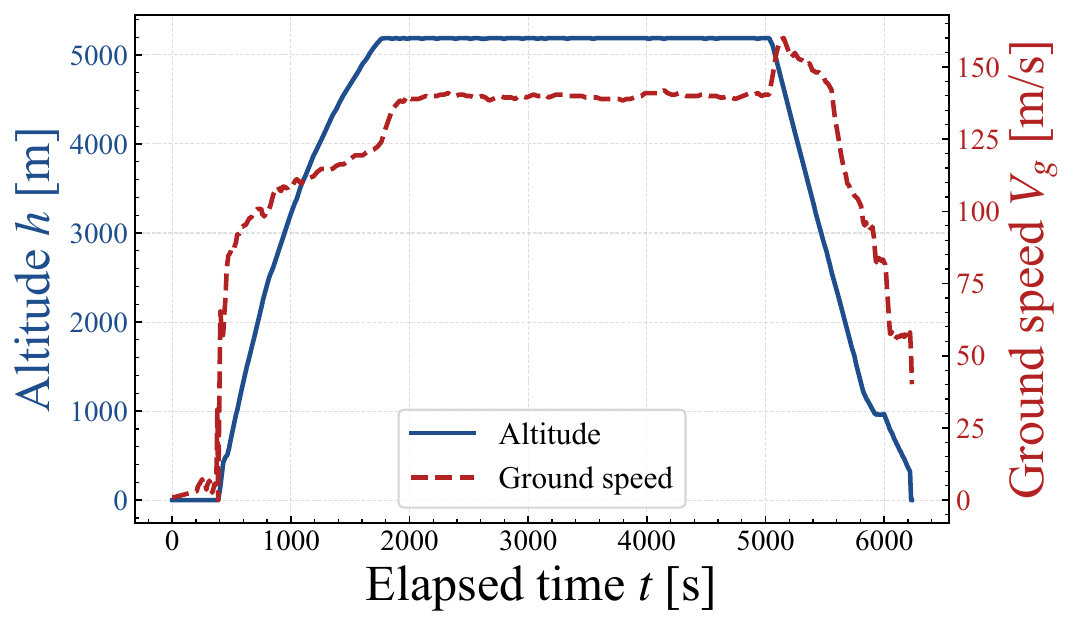}
    \caption{Representative Flight Profile Showing Altitude and Ground Speed Variation with Time (Ahmedabad to Nagpur, 31 October 2025)}
    \label{fig:profile}
\end{minipage}
\hfill
\begin{minipage}{0.49\textwidth}
  \centering
  \includegraphics[width=\textwidth]{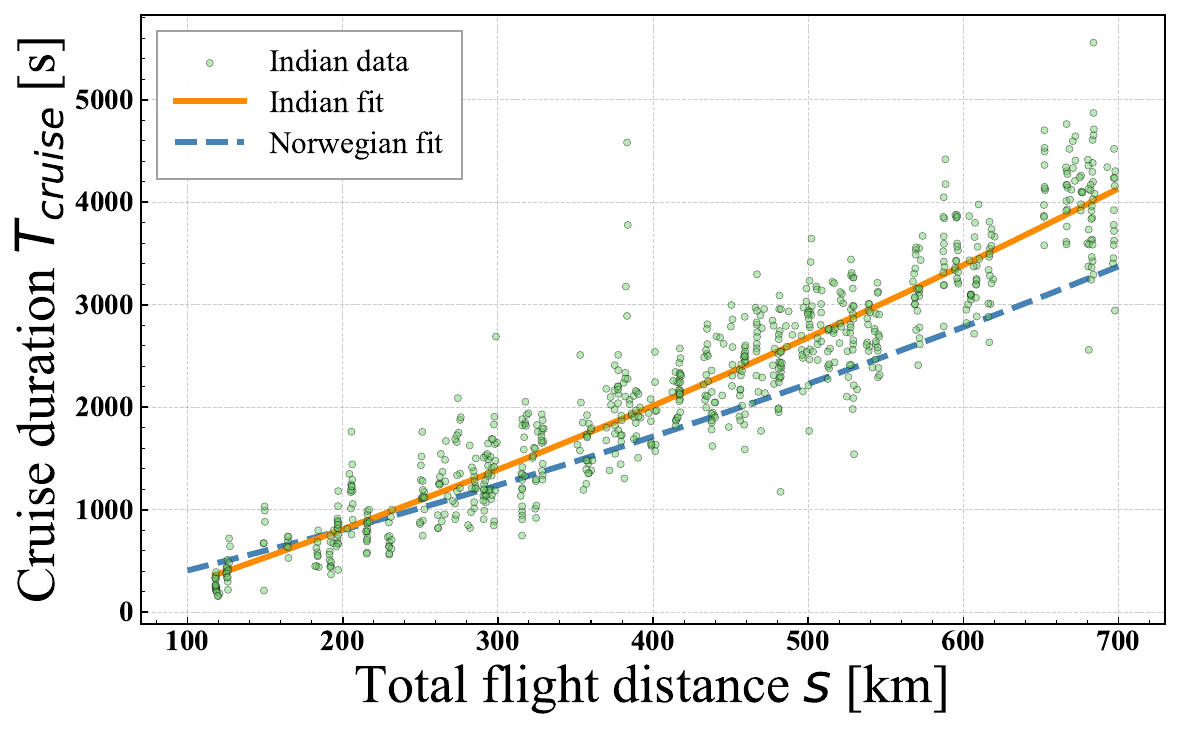}
  \caption{Cruise Duration with Flight Distance}
  \label{fig:cruise_duration}
\end{minipage}
\end{figure}

The mission model is based on data from FlightRadar24 (FR24)~\cite{flightradar24}, which logs the position, altitude, speed, and direction of an aircraft throughout a flight. By regional operations we mean short-haul domestic flights of 100 to 700~km, typically between secondary and tertiary cities. About 800 such flights were collected in India for the period August 2025 to January 2026. The aim is to describe how these flights are flown on average, in a form that can be used for aircraft sizing. Table~\ref{tab:adsb_record} shows part of one FR24 record, and Figure~\ref{fig:profile} shows the altitude and ground speed of the same flight.

\begin{table}[!htb]
\centering
\caption{Representative ADS-B Flight Record Used for Mission Reconstruction}
\label{tab:adsb_record}
\setlength{\tabcolsep}{4pt}
\resizebox{\textwidth}{!}{%
\begin{tabular}{lllllll}
\toprule
\textbf{Timestamp} & \textbf{UTC} & \textbf{Callsign} & \textbf{Position} & \textbf{Altitude (ft)} & \textbf{Speed (knots)} & \textbf{Direction} \\
\midrule
1761916508 & 2025-10-31T13:15:08Z & IGO7247 & 23.071621,72.618172 & 0 & 2 & 269 \\
1761919618 & 2025-10-31T14:06:58Z & IGO7247 & 22.177185,75.688858 & 17025 & 272 & 110 \\
1761922741 & 2025-10-31T14:59:01Z & IGO7247 & 21.09359,79.046143 & 0 & 78 & 323 \\
\bottomrule
\end{tabular}%
}
\setlength{\tabcolsep}{6pt}
\vspace{2mm}

{\footnotesize Three rows selected from 401 total records (first, middle, and last). Data shown as received from FlightRadar24~\cite{flightradar24}.}
\end{table}

\begin{figure}[!htb]
\centering
\begin{minipage}{0.49\textwidth}
  \centering
  \includegraphics[width=\textwidth]{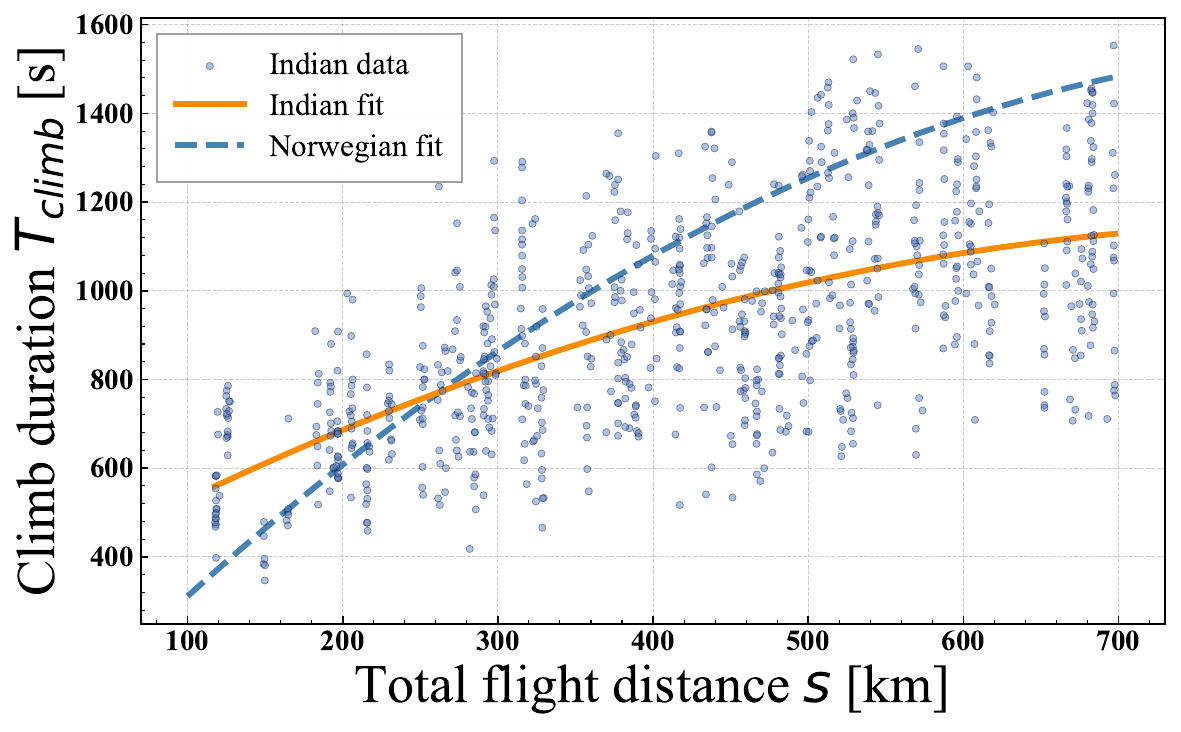}
  \caption{Climb Duration with Flight Distance}
  \label{fig:climb_duration}
\end{minipage}
\hfill
\begin{minipage}{0.49\textwidth}
  \centering
  \includegraphics[width=\textwidth]{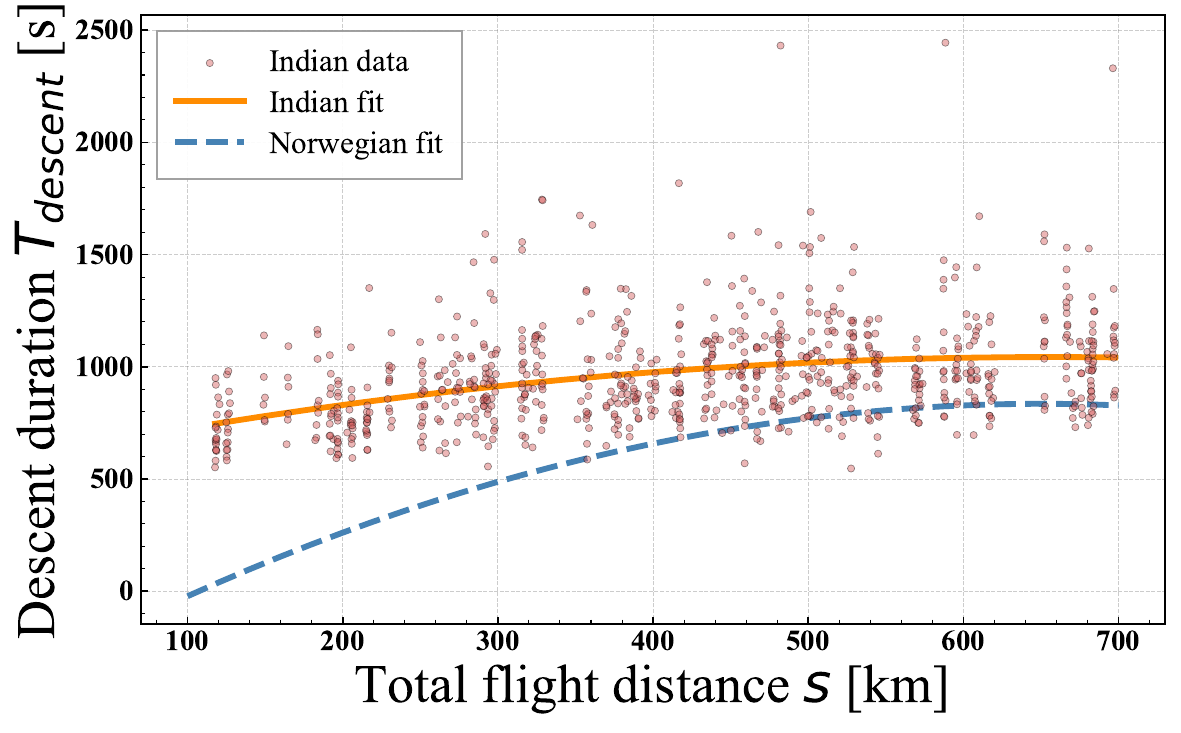}
  \caption{Descent Duration with Flight Distance}
  \label{fig:descent_duration}
\end{minipage}
\end{figure}

The flight in Figure~\ref{fig:profile} is an ATR~72\nobreakdash-600 from Ahmedabad to Nagpur, the longest flight in the dataset. The approach follows the Norwegian short-haul study of Anker et al.~\cite{anker2025}, who also used FR24 data to build mission profiles for electric aircraft.

Each flight was divided into climb, cruise, and descent using its altitude trace, which was first smoothed with a running median. The aircraft was taken as airborne above 300~ft. Climb ended when the aircraft first reached 95\% of its maximum altitude, and descent began when it last left that level. The flight distance $s$ is the great-circle distance between the first and last airborne points. Cruise altitude is the median altitude between the end of climb and the start of descent, and the mean rate of climb is this altitude divided by the climb time. Flights whose climb time was more than two standard deviations away from an initial quadratic fit were removed as outliers. Each mission parameter was then fitted with a quadratic function of flight distance. Anker et al.\ used the same form, so the two sets can be compared directly.

\begin{figure}[!htb]
\centering
\begin{minipage}{0.49\textwidth}
  \centering
  \includegraphics[width=\textwidth]{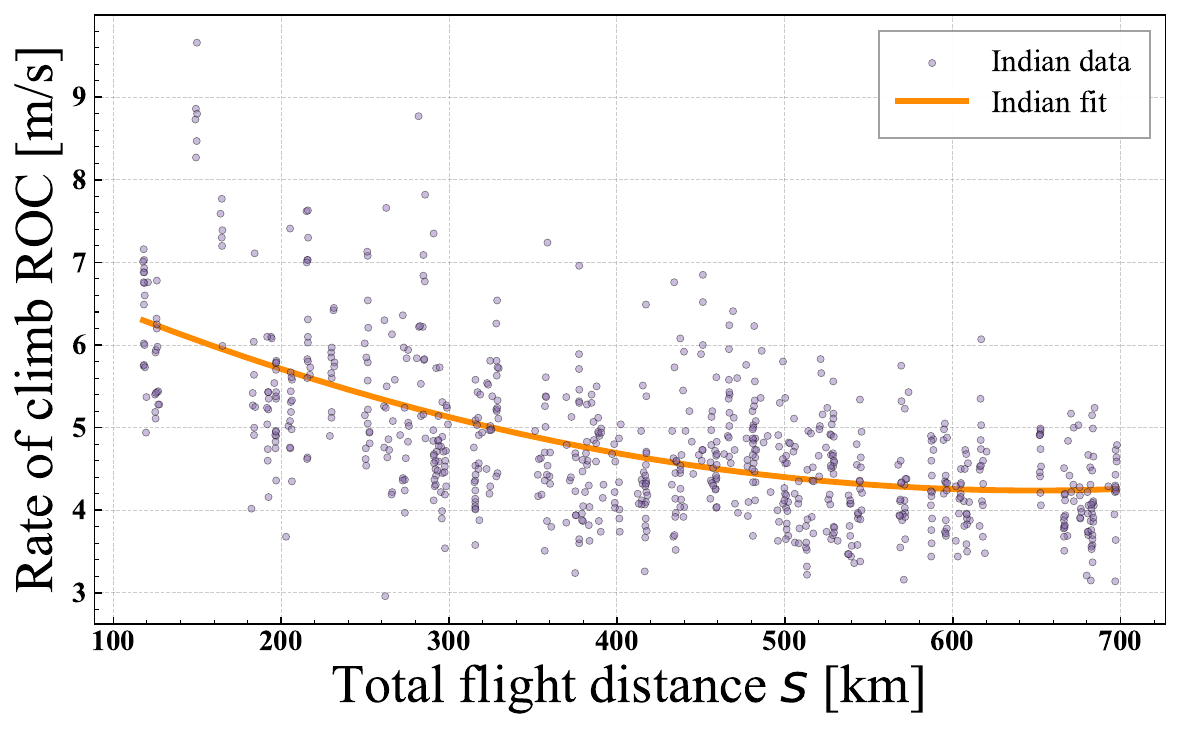}
  \caption{Rate of Climb with Flight Distance}
  \label{fig:roc}
\end{minipage}
\hfill
\begin{minipage}{0.49\textwidth}
  \centering
 \includegraphics[width=\textwidth]{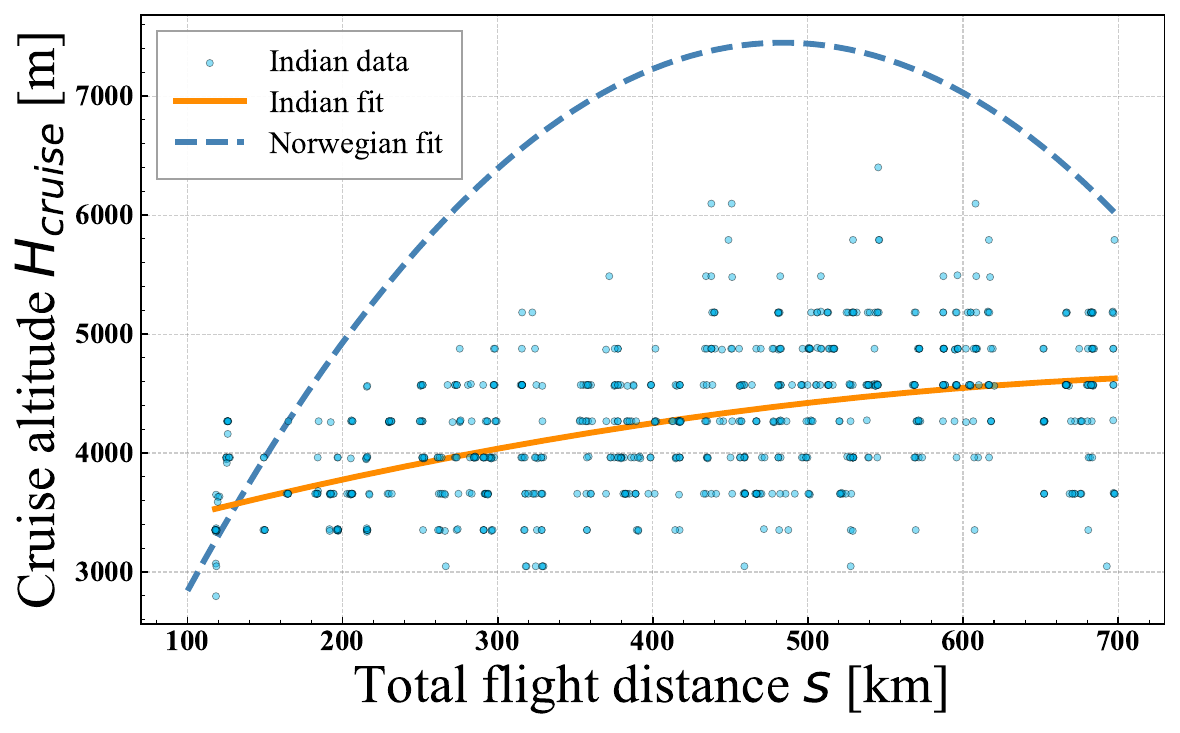}
\caption{Cruise Altitude with Flight Distance}
\label{fig:cruise_altitude}
\end{minipage}
\end{figure}

\begin{table}[!htb]
\centering
\caption{Regression Models for Mission Parameters as Functions of Flight Distance}
\label{tab:regression}
\setlength{\tabcolsep}{4pt}
\resizebox{\textwidth}{!}{%
\begin{tabular}{llll}
\toprule
\textbf{Parameter} & \textbf{Indian Regression Equation} & \textbf{Indian \(R^{2}\)} & \textbf{Norwegian Regression Equation~\cite{anker2025}} \\
\midrule
\(T_{\rm climb}\) [s]
& \(-1.117283\times10^{-3}s^{2} + 1.891927s + 352.33\) &\(R^{2}=0.3957\)
& \(-0.002016s^{2}+3.567s-25.09\) \\

\(T_{\rm cruise}\) [s]
& \(2.081802\times10^{-3}s^{2} + 4.777827s - 229.61\) &\(R^{2}=0.8876\)
& \(0.001969s^{2}+3.369s+51.54\) \\

\(T_{\rm descent}\) [s]
& \(-1.024436\times10^{-3}s^{2} + 1.345064s + 602.14\) &\(R^{2}=0.1327\)
& \(-0.002829s^{2}+3.6802s-361.6\) \\

\(H_{\rm cruise}\) [m]
& \(-2.225576\times10^{-3}s^{2} + 3.705686s + 3124.89\) & \(R^{2}=0.2580\)
& \(-0.03124s^{2}+30.24s+130.9\) \\

ROC [m/s]
& \(7.304208\times10^{-6}s^{2} - 9.478863\times10^{-3}s + 7.31\) & \(R^{2}=0.3674\)
& N/A \\
\bottomrule
\end{tabular}%
}
\end{table}

Figures~\ref{fig:cruise_duration} to~\ref{fig:cruise_altitude} show the fitted trends, and Table~\ref{tab:regression} gives the equations. Cruise duration follows flight distance most closely and makes up most of the mission on longer flights, as was also reported in~\cite{anker2025}. Climb duration increases with distance as well, but for flights longer than about 260~km it is lower than in the Norwegian study~\cite{anker2025}. Flights longer than about 200~km, on the other hand, spend more time in cruise than the Norwegian ones. Descent duration depends only weakly on distance and is widely scattered, probably because of operational factors such as air traffic control (ATC). Between 200 and 700~km, the fitted climb time rises from about 690 to 1130~s and the cruise altitude from about 3.8 to 4.6~km, which a single average mission would miss. These altitudes are well below the 7.6~km of the ATR~72\nobreakdash-600 reference mission used in Section~\ref{sec:conventional}. The fitted rate of climb falls from about 6.4~m/s at 100~km to 4.3~m/s at 700~km. The Indian and Norwegian curves therefore differ in climb, cruise and descent times as well as in cruise altitude, so a mission model from one country should not be assumed to hold in another.

Cruise duration is the only parameter that distance predicts well ($R^2=0.8876$). The other coefficients of determination lie between 0.13 and 0.40, so these fits should be read as average trends and not as predictions for a single flight. The scatter around the fits was not carried into the aircraft sizing. The Indian equations are used in Sections~\ref{sec:conventional} and~\ref{sec:retrofit} to build the operational short-haul mission of the ATR~72\nobreakdash-600.

\section{Conventional Sizing and Mission Comparison for Regional Aircraft}\label{sec:conventional}

This section sets up the conventional versions of the ATR~72\nobreakdash-600 and the Dornier~228. It shows how much the choice of mission affects the sizing, and it gives a consistent starting point for the electric aircraft. Three mission cases are considered:

\begin{enumerate}
    \item ATR~72\nobreakdash-600 reference cruise mission based on manufacturer data~\cite{atr2022_72600},
    \item ATR~72\nobreakdash-600 operational short-haul mission reconstructed from FlightRadar24 (FR24) operational data,
    \item Dornier~228 regional cruise mission~\cite{ruag2015dornier}.
\end{enumerate}

\subsection{Mission Definition and Profiles}\label{subsec:mission_definition}

\begin{figure}[!htb]
\centering
\includegraphics[width=\textwidth]{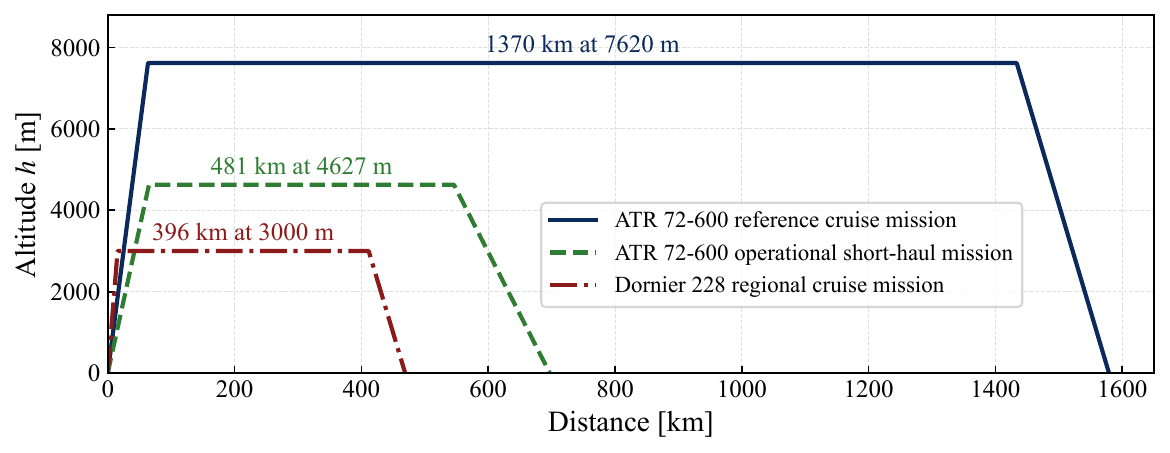}
\caption{Comparison of Mission Profiles for the Three Conventional Baseline Cases. Cruise altitudes and cruise distances are to scale; climb and descent are drawn schematically.}
\label{fig:mission_profiles}
\end{figure}

Figure~\ref{fig:mission_profiles} compares the altitude profiles of the three missions. The reference cruise mission of the ATR~72\nobreakdash-600 is its nominal design mission of 1370~km at a cruise altitude of approximately 7620~m. The operational short-haul mission is based on the longest flight in the FR24 dataset, the one shown in Figure~\ref{fig:profile}. Its total flight distance, with climb and descent included, is approximately 697~km, of which 481~km is cruise at an altitude of 4627~m. The regional cruise mission of the Dornier~228 is shorter, with a cruise range of approximately 396~km at approximately 3000~m.

All three cases use the same simplified mission of climb, cruise, and descent, so that the aircraft can be compared on a common basis. We call this a single-leg mission. It is suited to studying trends and range at the preliminary design stage, not to certification-level design.

In airline operation, a flight must also carry reserves: contingency fuel, fuel for diversion to an alternate airport, and a final reserve for holding~\cite{easa2023airops}. For battery-electric aircraft, no dedicated reserve rule has yet been established, and the existing time-based fuel rules are applied by analogy~\cite{gama2023range,wolleswinkel2024partI}. The reserve needed for a given flight also depends on the alternate airports, the weather, and the procedures of the airline, so there is no single design value for it~\cite{wolleswinkel2024partI}. We therefore do not model diversion and holding explicitly. Instead, part of the battery charge is held back, as described in Section~\ref{sec:methodology}. This margin is a simple allowance. It does not show that diversion and holding requirements are met, and modeling them explicitly would increase the battery mass and reduce the range. Reserve missions flown on battery energy or on a separate fuel-based system~\cite{devries2024partII} are an important extension of this work and are left for future study.

\subsection{Conventional Sizing Framework}

Table~\ref{tab:aerodynamic_parameters} gives the aerodynamic parameters of the ATR~72\nobreakdash-600. The initial values came from published literature on ATR~72-class turboprop aircraft and from conceptual design references. They were then adjusted until the sizing reproduced the published characteristics of the aircraft.

\begin{table}[!htb]
\centering
\caption{Aerodynamic Parameters for the ATR~72\nobreakdash-600}
\label{tab:aerodynamic_parameters}
\begin{tabular}{lccc}
\toprule
\textbf{Parameter} & \textbf{Clean} & \textbf{Take-off} & \textbf{Landing} \\
\midrule
\(C_{D_0}\) & 0.023 & 0.0322 & 0.046 \\
\(C_{L_{\rm max}}\) & 1.5 & 2.1 & 2.62 \\
Oswald efficiency \(e\) & 0.71 & 0.70 & 0.65 \\
\bottomrule
\end{tabular}
\end{table}

The operating empty mass (OEM) is the sum of the structural empty mass and the propulsion-system mass:
\begin{equation}
W_{\rm OEM}=W_{\rm e}+W_{\rm PT},
\end{equation}
where \(W_{\rm e}\) is the structural empty mass, including the airframe, onboard systems, and fixed equipment, and \(W_{\rm PT}\) is the propulsion-system mass, which for a conventional aircraft is the gas-turbine installation. Published data for the ATR~72\nobreakdash-600 give an operating empty-mass fraction of \(f_{\rm OEM}=0.59\)~\cite{atr2022_72600} and a propulsion-system fraction of \(f_{\rm PT}=0.05\)~\cite{easa_pw127xt,devries2018preliminary}. The structural empty-mass fraction is therefore \(f_{\rm empty}=0.54\). The same value is used later for the electric aircraft, whose propulsion-system mass is calculated separately. Table~\ref{tab:mission_requirements} lists the mission and performance requirements from the manufacturer~\cite{atr2022_72600}. The payload is kept at the nominal design value of 7400~kg throughout.

\begin{table}[!htb]
\centering
\caption{Mission and Performance Parameters for the ATR~72\nobreakdash-600}
\label{tab:mission_requirements}
\begin{tabular}{ll ll}
\toprule
\textbf{Parameter} & \textbf{Value} & \textbf{Parameter} & \textbf{Value} \\
\midrule
Take-off field length \(S_{TO}\) [m] & 1315 & Cruise speed \(V_{\rm cr}\) [m/s] & 139 \\
Stall speed \(V_S\) [m/s] & 48 & Cruise altitude \(H_{\rm cruise}\) [m] & 7620 \\
Aspect ratio (AR) & 12 & Rate of climb (ROC) [m/s] & 6.888 \\
Cruise Range \(R_{\rm cruise}\) [km] & 1370 & Structural empty mass fraction \(f_{\rm empty}\) & 0.54 \\
Payload mass $W_{\rm p}$ [kg] & 7400 & SFC [lb/hp-hr] (constant -- all segments) & 0.439 \\
\bottomrule
\end{tabular}
\end{table}

Take-off and climb of the ATR~72\nobreakdash-600 were evaluated with standard performance equations~\cite{anderson2015introduction}. The fuel used in these segments was estimated from
\begin{equation}
W_f = \text{SFC} \times P_{\rm sh} \times t
\end{equation}
where \(SFC\) [kg/kW-s] is the brake specific fuel consumption, \(P_{\rm sh}\) is the shaft power, and \(t\) is the duration of the segment. The SFC values in the tables were converted to these units first. Cruise fuel was calculated with the Breguet range equation. The MTOM was then found by iteration, as the sum of payload, operating empty mass, and mission fuel. The propulsive efficiencies and throttle settings in Table~\ref{tab:mission_segment_properties} are typical values from conceptual design studies of regional aircraft~\cite{devries2018preliminary}.

\begin{table}[!htb]
\centering
\caption{Assumed ATR~72\nobreakdash-600 Aircraft Properties for Mission Segments}
\label{tab:mission_segment_properties}
\begin{tabular}{lccc}
\toprule
\textbf{Segment} & \textbf{Throttle [-]} & \textbf{Propulsive efficiency \(\eta_p\) [-]} & \textbf{Velocity [m/s]} \\
\midrule
Take-off & 1.0 & 0.7 & \(1.2V_S\) \\
Climb & 0.9 & 0.7 & \(1.2V_S\) \\
Cruise & 0.85 & 0.85 & 139 \\
Descent & 0.07 & 0.65 & \(1.3V_S\) \\
\bottomrule
\end{tabular}
\end{table}

\begin{figure}[!htb]
\centering
\begin{minipage}{0.49\textwidth}
  \centering
  \includegraphics[width=\textwidth]{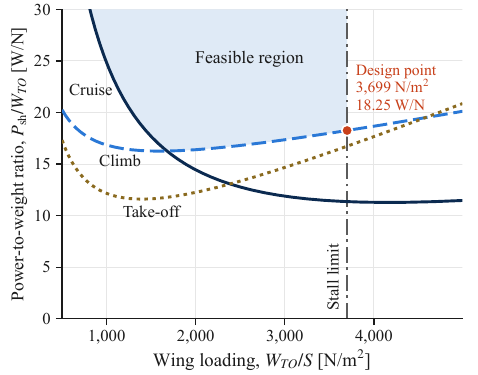}
    \caption{Performance Constraint Diagram for the ATR~72\nobreakdash-600 Reference Aircraft. The circle marks the design point.}
    \label{fig:atr72_constraint}
\end{minipage}
\hfill
\begin{minipage}{0.49\textwidth}
  \centering
  \includegraphics[width=\textwidth]{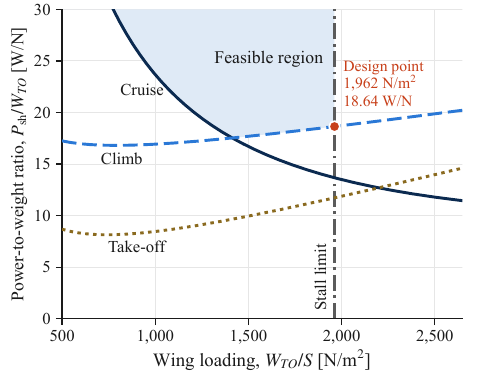}
    \caption{Performance Constraint Diagram for the Dornier~228 Aircraft. The circle marks the design point.}
    \label{fig:dornier_constraint}
\end{minipage}
\end{figure}

The design point of each aircraft was found from a constraint analysis of shaft power-to-weight ratio (\(P_{\rm sh}/W_{TO}\)) against wing loading (\(W_{TO}/S\)). In these two ratios, \(W_{TO}\) is the take-off weight in newtons. Figures~\ref{fig:atr72_constraint} and~\ref{fig:dornier_constraint} show the constraint diagrams. For both aircraft the design point lies where the stall limit meets the climb requirement, because take-off and cruise need less shaft power at that wing loading. Engine failure during climb was not considered.

The conventional Dornier~228 was sized with Raymer's method~\cite{raymer2024}. Its aerodynamic data, mission requirements, and segment assumptions are given in Appendix Tables~\ref{tab:aerodynamic_parameters_dornier_228},~\ref{tab:mission_requirements_dornier_228}, and~\ref{tab:mission_segment_properties_dornier_228}. Based on the data reported by Finger et al.~\cite{finger2022cross}, the operating empty-mass fraction is \(f_{\rm OEM}=0.60\). Without the propulsion system, the structural empty-mass fraction is \(f_{\rm empty}=0.545\). Table~\ref{tab:constraint_comparison_dornier_228} compares the design point with that of Finger et al.~\cite{finger2022cross}. The two agree closely, so the constraint analysis is consistent with their study.

\begin{table}[!htb]
\centering
\caption{Constraint Diagram Comparison Against Finger et al. for the Dornier~228 Configuration}
\label{tab:constraint_comparison_dornier_228}
\small
\begin{tabular}{lcc}
\toprule
\textbf{Aircraft Design Point}
& \makecell{\textbf{Present Work}}
& \makecell{\textbf{Finger et al.~\cite{finger2022cross}}} \\
\midrule
\(\left(\frac{P_{\rm sh}}{W_{TO}}\right) \left[\frac{W}{N}\right]\) & 18.64 & 18.65 \\
\(\left(\frac{W_{TO}}{S}\right) \left[\frac{N}{m^{2}}\right]\) & 1962 & 1957 \\
\bottomrule
\end{tabular}
\end{table}

\subsection{Operational Short-Haul Mission Modeling}

The operational short-haul mission of the ATR~72\nobreakdash-600 comes from the regression models in Table~\ref{tab:regression}. For a total flight distance of \(s = 697\)~km, they give the climb, cruise, and descent times, the cruise altitude, and the rate of climb listed in Table~\ref{tab:regression_short_haul}.

\begin{table}[!htb]
\centering
\caption{Regression-Based Mission Parameters for the Operational Short-Haul Mission}
\label{tab:regression_short_haul}
\begin{tabular}{ll ll}
\toprule
\textbf{Parameter} & \textbf{Value} & \textbf{Parameter} & \textbf{Value} \\
\midrule
\(T_{\rm climb}\) [s] & 1128 & ROC [m/s] & 4.25 \\
\(T_{\rm cruise}\) [s] & 4112 & \(R_{\rm cruise}\) [km] & 481 \\
\(T_{\rm descent}\) [s] & 1042 & \(H_{\rm cruise}\) [m] & 4627 \\
\bottomrule
\end{tabular}
\end{table}

Compared with the reference mission, the cruise is shorter and lower, and the climb is slower. These differences change the power demand and the fuel consumption, and therefore the size of the aircraft.

\subsection{Conventional Sizing Results and Comparison}

Table~\ref{tab:conventional_sizing_comparison} compares the published data of the ATR~72\nobreakdash-600~\cite{atr2022_72600} with the aircraft sized for the reference mission and for the operational short-haul mission. For the reference mission, the computed MTOM differs by less than 1\% from the manufacturer value. The aerodynamic coefficients were adjusted to match this aircraft, so the agreement shows that the model reproduces it, but it is not an independent validation.

\begin{table}[!htb]
\centering
\caption{Conventional Sizing Comparison of ATR~72\nobreakdash-600 Mission Cases}
\label{tab:conventional_sizing_comparison}
\small
\resizebox{\textwidth}{!}{%
\begin{tabular}{lccc}
\toprule
\textbf{Parameter}
& \makecell{\textbf{ATR~72\nobreakdash-600}\\\textbf{Reference Aircraft}~\cite{atr2022_72600}}
& \makecell{\textbf{ATR~72\nobreakdash-600}\\\textbf{Reference Cruise Mission}}
& \makecell{\textbf{ATR~72\nobreakdash-600}\\\textbf{Operational Short-Haul Mission}} \\
\midrule
MTOM  \(W_{TO}\) [kg] & 23000 & 23018.18 & 20302.58  \\
Cruise Range \(R_{\rm cruise}\) [km] & 1370 & 1370 & 481  \\
Payload mass \(W_{\rm p}\) [kg] & 7400 & 7400 & 7400  \\
Fuel mass \(W_{f}\) [kg] & 2000 & 2037.45 & 924.1  \\
OEM [kg] & 13600 & 13580.73 & 11978.52  \\
Wing Area \(S\) [m\(^2\)] & 61 & 61.046 & 53.844  \\
Shaft Power \(P_{\rm sh}\) [kW] & 4100 & 4121.0 & 3634.8  \\
\bottomrule
\end{tabular}%
}
\end{table}
For the operational short-haul mission, the MTOM falls from 23,018 to 20,303~kg, a drop of 12\%, and the fuel mass from 2037 to 924~kg, a drop of 55\%. Most of this comes from the shorter range, so it should not be read as the effect of the flight profile alone. It does show that an aircraft designed for the reference mission carries mass that shorter regional flights do not need.

\begin{table}[!htb]
\centering
\caption{Conventional Sizing Comparison of Dornier~228 Against Finger et al.}
\label{tab:conventional_sizing_comparison_dornier_228}
\small
\begin{tabular}{lcc}
\toprule
\textbf{Parameter}
& \makecell{\textbf{Finger et al.}~\cite{finger2022cross}}
& \makecell{\textbf{Dornier~228}\\\textbf{Regional Cruise Mission}} \\
\midrule
MTOM \(W_{TO}\) [kg] & 6441 & 6415.85 \\
Cruise Range \(R_{\rm cruise}\) [km] & 396 & 396 \\
Payload mass \(W_{\rm p}\) [kg] & 1960 & 1960 \\
Fuel mass \(W_{f}\) [kg] & 615 & 606.4 \\
OEM [kg] & 3866 & 3849.5 \\
Wing Area \(S\) [m\(^2\)] & 32.3 & 32.08 \\
Shaft Power  \(P_{\rm sh}\) [kW] & 1178.4 & 1173.2 \\
\bottomrule
\end{tabular}
\end{table}

The results for the Dornier~228 (Table~\ref{tab:conventional_sizing_comparison_dornier_228}) agree closely with those of Finger et al.~\cite{finger2022cross}. The differences in MTOM, fuel mass, wing area, and shaft power are small, which shows that the two implementations are consistent.

\section{Energy-Based Sizing Framework for Electric Aircraft}\label{sec:methodology}

Sizing an electric aircraft means finding the maximum take-off mass ($W_{TO}$), installed power, battery mass, and motor mass that together satisfy a given mission. The battery mass stays essentially constant during the flight, so aircraft mass, power demand, and energy consumption all depend on one another, and the result is sensitive to both the mission and the assumed technology~\cite{riboldi2016}. The framework used here calculates the power and energy of every flight segment, derives the battery and motor masses from them, and repeats the calculation until $W_{TO}$ stops changing.

\begin{figure}[!htb]
\centering
\includegraphics[width=0.88\textwidth]{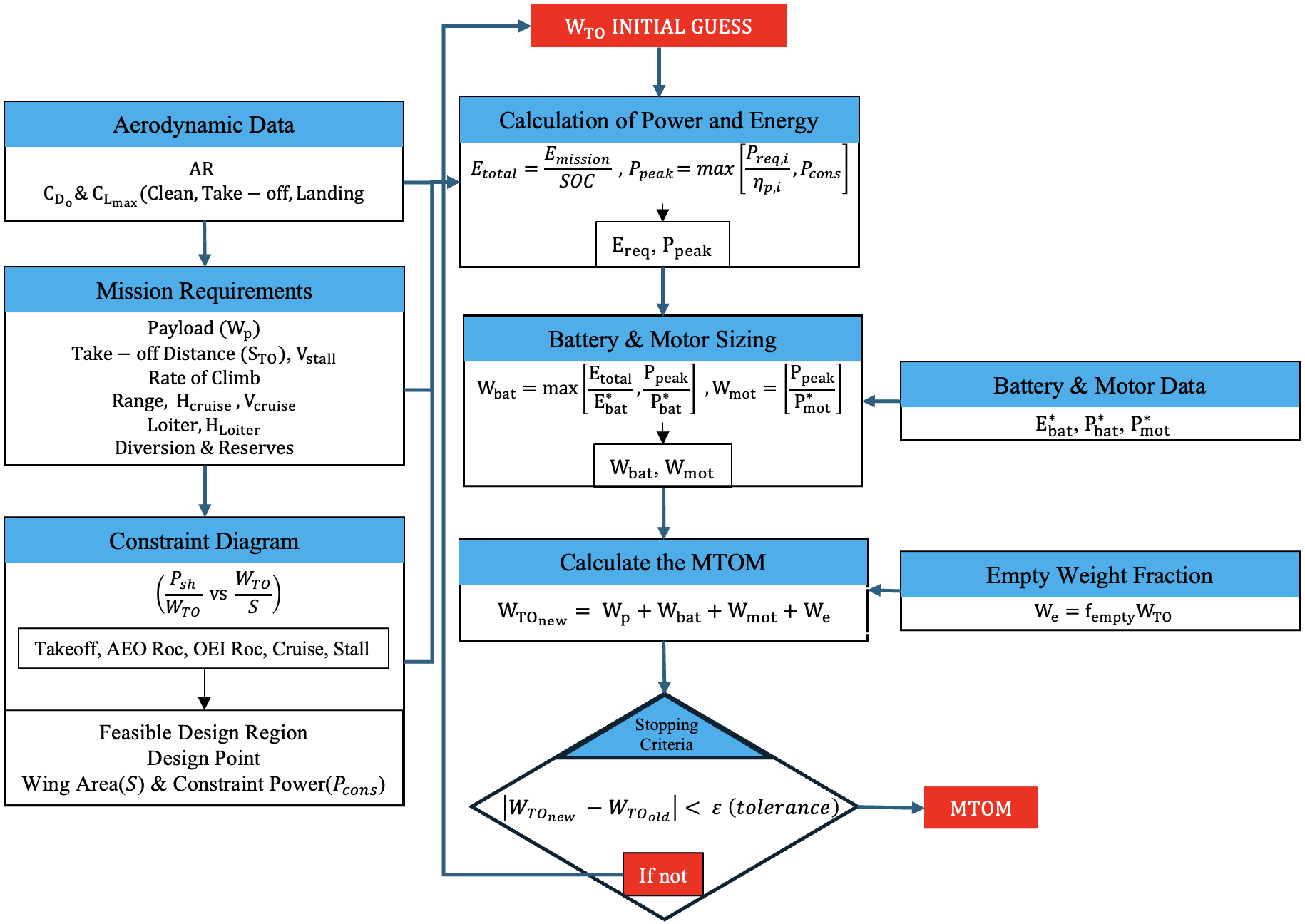}
\caption{Energy-Based Electric Aircraft Sizing Framework}
\label{fig:sizing_framework}
\end{figure}

The inputs are the mission (range, climb rate, and phase durations), the aerodynamic characteristics (aspect ratio, drag polar, and maximum lift coefficient), and the technology level, which is described by the battery specific energy \(E_{\rm bat}^*\), battery specific power \(P_{\rm bat}^*\), motor specific power \(P_{\rm mot}^*\), and structural empty-mass fraction \(f_{\rm empty}\). Figure~\ref{fig:sizing_framework} shows the procedure, which follows earlier work on the conceptual design of electric aircraft~\cite{devries2018preliminary,finger2019initial,riboldi2016}.

The first step is a constraint analysis of $P_{\rm sh}/W_{TO}$ against $W_{TO}/S$, which gives the feasible design space and the design point. The design point fixes the wing area $S$ and the constraint power $P_{\rm cons}$, that is, the shaft power needed at that point. Take-off, climb, and descent are flown at~\cite{anderson2015introduction}
\begin{equation}
V_{\rm takeoff} = 1.2 V_S, \quad V_{\rm climb} = 1.2 V_S, \quad V_{\rm descent} = 1.3 V_S,
\end{equation}
where \(V_S\) is the stall speed. The cruise speed \(V_{\rm cr}\) is given in Table~\ref{tab:mission_requirements} and Appendix Table~\ref{tab:mission_requirements_dornier_228}. Because \(V_S\) is the stall speed in the landing configuration, the climb at \(1.2V_S\) requires a lift coefficient above the clean maximum, although the climb power is calculated with the clean drag polar. Using the take-off flap drag instead would increase the MTOM of the resized aircraft in Section~\ref{sec:resizing_at_optimal_range} by about 1.5\% for the ATR~72\nobreakdash-600 and 0.5\% for the Dornier~228 at the same cruise range.

The power required in each segment follows from the aerodynamic and performance relations. The mission energy is the sum over all segments:
\begin{equation}
E_{\rm mission} = \sum_{i} \frac{P_{\rm req,i} t_i}{\eta_{\rm p,i}}
\end{equation}
where \(P_{\rm req,i}\), \(t_i\), and \(\eta_{\rm p,i}\) are the power required, the duration, and the propulsive efficiency of segment \(i\).

A usable state-of-charge fraction of \(SOC = 0.8\) is assumed throughout, which means that 20\% of the nominal battery energy is kept in reserve. The reserve serves two purposes. First, it is a simple allowance for contingency, diversion, and holding, which are not modeled in the mission (Section~\ref{subsec:mission_definition}). Second, it limits the depth of discharge in normal operation, which helps to preserve battery life, and it is meant to leave enough power for demanding maneuvers at low charge, such as a balked landing~\cite{hallock2024parametric,devries2024metrics}. Reported values of the reserve or unusable charge of electric aircraft span approximately 5--44\%, depending on the battery model and on the aircraft and mission assumptions. The capacity below the battery-life limit may also be used in rare emergencies~\cite{hallock2024parametric}. Our value of 20\% lies within this range, but this does not show that it is sufficient for a full diversion followed by holding.

A larger reserve would cost range. With 30\% (\(SOC = 0.7\)), the battery energy required for a given mission would increase by approximately 14\% (\(0.8/0.7\)), before any growth in aircraft mass. Seen the other way, the usable energy of a given battery would fall by 12.5\% (\(0.7/0.8\)), and the cruise range by slightly more, because the energy used outside cruise is fixed. The sizing was not repeated for other reserve levels.

The total battery energy is then
\begin{equation}
E_{\rm total} = \frac{E_{\rm mission}}{SOC}.
\end{equation}

The propulsion system is sized by the highest power needed in any mission segment or at the design point, so that both requirements are met:
\begin{equation}
P_{\rm peak} = \max[P_{\rm sh,i}, P_{\rm cons}],
\end{equation}
where \(P_{\rm sh,i} = P_{\rm req,i}/\eta_{\rm p,i}\) is the shaft power in segment \(i\).

\subsection{Battery and Motor Sizing}

The battery has to meet both the energy and the power demand, so its mass is the larger of two values:
\begin{equation}\label{eq:battery_mass}
W_{\rm bat} = \max \left[ \frac{E_{\rm total}}{E_{\rm bat}^*}, \frac{P_{\rm peak}}{P_{\rm bat}^*} \right]
\end{equation}

Here \(E_{\rm bat}^*\) and \(P_{\rm bat}^*\) are pack-level values. They are assumed to stay constant during the mission, and so is the battery efficiency. Changes of voltage with state of charge, power fade, heating, aging, and internal resistance are therefore neglected. Such first-order models are common in preliminary sizing~\cite{devries2018preliminary,finger2022cross}, because they show the trends at aircraft level without a detailed electrochemical model of the battery. They do, however, leave out effects that would reduce the available energy and power in practice.

The motor is sized by power alone:
\begin{equation}
W_{\rm mot} = \frac{P_{\rm peak}}{P_{\rm mot}^*}
\end{equation}

\subsection{MTOM Convergence}

The MTOM follows from the mass balance
\begin{equation}
W_{TO} = W_{\rm p} + W_{\rm bat} + W_{\rm mot} + W_{\rm e}.
\end{equation}

The structural empty-mass fraction \(f_{\rm empty}\) from Section~\ref{sec:conventional} is assumed to be the same for the conventional and the electric aircraft, so the structure grows in proportion to the MTOM:
\begin{equation}
W_{\rm e} = f_{\rm empty} W_{TO}.
\end{equation}

The motor mass is accounted for separately. Power electronics, cooling, and wiring are assumed to be covered by the structural empty-mass fraction, and electrical losses are neglected. The calculation is repeated until the change in MTOM is smaller than a set tolerance:
\begin{equation}
|W_{TO}^{\rm (new)} - W_{TO}^{\rm (old)}| < \varepsilon.
\end{equation}

Taxi-out is assumed to use 0.5\% of the mission energy, and landing and taxi-in a further 0.1\%.

\subsection{Verification of the Electric Aircraft Sizing Framework}\label{subsec:verification}

The framework was checked against the electric Dornier~228 of Finger et al.~\cite{finger2022cross}. The aim is to make sure that the equations are implemented correctly under the same mission and technology assumptions.

The verification mission has a cruise of 396~km at 3000~m and 115~m/s, followed by a diversion of 270~km at 1000~m and 82~m/s, and a loiter of 30 minutes at 450~m and 53~m/s. The payload is 1960~kg, and the propulsive efficiency is \(\eta_p = 0.8\) throughout, as in the study of Finger et al.~\cite{finger2022cross}. The technology values are also theirs: a battery specific energy of \(1500~\mathrm{Wh/kg}\), a battery specific power of \(6~\mathrm{kW/kg}\), and a motor specific power of \(5.92~\mathrm{kW/kg}\). The remaining inputs are given in Appendix Tables~\ref{tab:aerodynamic_parameters_dornier_228} and~\ref{tab:mission_requirements_dornier_228}. Table~\ref{tab:Validation_results_dornier_228} compares the results with the published values.

\begin{table}[!htb]
\centering
\caption{Verification of the Present Sizing Framework Against Finger et al. for the Dornier~228 Configuration}
\label{tab:Validation_results_dornier_228}
\small

\begin{tabular}{lcc}
\toprule
\textbf{Parameter} &
\textbf{Present Work} &
\textbf{Finger et al. \cite{finger2022cross}}\\
\midrule
MTOM \(W_{TO}\) [kg] & 8169.59 & 8168 \\
Battery mass \(W_{\rm bat}\) [kg] & 1504.82 & 1504 \\
Motor mass \(W_{\rm mot}\) [kg] & 252.34 & 252 \\
Structural empty mass \(W_{\rm e}\) [kg] & 4452.43 & 4452 \\
Wing Area \(S\) [m$^2$] & 40.848 & 40.9 \\
\bottomrule
\end{tabular}

\end{table}

All five quantities agree with the values of Finger et al.~\cite{finger2022cross} to within 0.2\%. The small differences come mainly from rounding and the convergence procedure. This shows that the equations are implemented correctly. It does not validate the predicted masses, because both methods rest on similar simplifications.

\section{Electric Retrofit Sizing and Payload--Range Characteristics at Baseline MTOM}\label{sec:retrofit}

A natural first step is to ask how far the existing aircraft could fly if their engines and fuel were replaced by motors and batteries. Such retrofits have received considerable attention, because they start from certified platforms and may need less development and certification effort than a new design~\cite{liu2021retrofit,ludowicy2023feasibility,juretzko2020performance}. Several studies and industrial programs have examined them, including some based on the Dornier~228~\cite{juretzko2020performance,zeroavia2024hyflyer}.

The geometry, aerodynamics, and structural layout are those of the conventional aircraft. The MTOM is kept at its conventional value, the payload at the design payload, and the structural empty-mass fraction \(f_{\rm empty}\) at the value used in Section~\ref{sec:conventional}. With the engine and fuel replaced by a battery and a motor, we look for the longest range that the aircraft can fly at this MTOM.

\begin{table}[!htb]
\centering
\caption{Electric Propulsion System Assumptions for Retrofit Analysis}
\label{tab:electric_system_assumptions}
\begin{tabular}{lc}
\toprule
\textbf{Parameter} & \textbf{Value} \\
\midrule
Battery specific energy \(E_{\rm bat}^*\) [Wh/kg] & 2000 \\
Battery specific power \(P_{\rm bat}^*\) [kW/kg] & 8 \\
Motor specific power \(P_{\rm mot}^*\) [kW/kg] & 70 \\
Battery energy kept in reserve & 20\% \\
\bottomrule
\end{tabular}
\end{table}

Table~\ref{tab:electric_system_assumptions} lists the battery and motor assumptions. They are intentionally optimistic, because the aim is an upper bound for a retrofit at the baseline MTOM and payload. Under aggressive assumptions, published projections reach 861~Wh/kg for battery packs in 2050~\cite{tiede2022battery} and about 50~kW/kg for motors~\cite{pastra2022specific}. The values used here are well above these and should be treated as hypothetical. The motor value was extrapolated from the projected motor trend, in line with the assumed improvement of the battery.

\subsection{Electric Retrofit Sizing at Baseline MTOM}

With geometry, payload, and MTOM fixed, the range is the unknown. The aircraft is sized for a trial range with the procedure of Section~\ref{sec:methodology}, and the range is adjusted until the calculated MTOM matches that of the conventional aircraft. For the operational short-haul mission, the mission parameters at each trial range come from the regression models of Section~\ref{sec:flight_data}. The other two cases keep the cruise altitude, speed, and rate of climb of their reference missions.

For the operational short-haul mission, the result is a total distance of 650~km, with a cruise range of 522~km at approximately 4593~m (Table~\ref{tab:regression_short_haul_electric}). Table~\ref{tab:electric_retrofit_results} gives the results for all three cases.

Even with these optimistic batteries, the retrofitted ATR~72\nobreakdash-600 cannot match the range of the conventional aircraft. On the reference mission its cruise range falls from 1370 to 875~km, because even at 2000~Wh/kg a battery stores far less energy per kilogram than fuel. On the operational short-haul mission it reaches approximately 522~km. The electric Dornier~228, on the other hand, has a longer cruise range than the conventional one, 740~km against 396~km, because the two cases use different mission definitions. The retrofit analysis considers only the single-leg mission, whereas the conventional mission includes additional reserve segments such as loiter and diversion. A larger share of the onboard energy is therefore available for cruise in the retrofit.

\begin{table}[!htb]
\centering
\caption{Regression-Derived Mission Parameters for the Electric Operational Short-Haul Case (\(s = 650\) km)}
\label{tab:regression_short_haul_electric}
\begin{tabular}{ll ll}
\toprule
\textbf{Parameter} & \textbf{Value} & \textbf{Parameter} & \textbf{Value} \\
\midrule
\(T_{\rm climb}\) [s] & 1110.03 & ROC [m/s] & 4.24 \\
\(T_{\rm cruise}\) [s] & 3755.54 & \(R_{\rm cruise}\) [km] & 522 \\
\(T_{\rm descent}\) [s] & 1043.61 & \(H_{\rm cruise}\) [m] & 4593.3 \\
\bottomrule
\end{tabular}
\end{table}

\begin{table}[!htb]
\centering
\caption{Electric Retrofit Sizing Results at Baseline MTOM for the Considered Mission Cases}
\label{tab:electric_retrofit_results}
\small
\resizebox{\textwidth}{!}{%
\begin{tabular}{lccc}
\toprule
\textbf{Parameter}
& \makecell{\textbf{ATR~72\nobreakdash-600}\\\textbf{Reference Cruise Mission}}
& \makecell{\textbf{ATR~72\nobreakdash-600}\\\textbf{Operational Short-Haul Mission}}
& \makecell{\textbf{Dornier~228}\\\textbf{Regional Cruise Mission}} \\
\midrule
MTOM \(W_{TO}\) [kg] & 23018.59 & 20305.93 & 6412.77 \\
Cruise Range \(R_{\rm cruise}\) [km] & 875 & 522 & 740 \\
Payload mass \(W_{\rm p}\) [kg] & 7400 & 7400 & 1960 \\
Battery mass \(W_{\rm bat}\) [kg] & 3129.68 & 1888.79 & 941.06 \\
Motor mass \(W_{\rm mot}\) [kg] &  58.87 & 51.93 & 16.75 \\
Structural empty mass \(W_{\rm e}\) [kg] & 12430.04 & 10965.20 & 3494.96 \\
Wing Area \(S\) [m\(^2\)] & 61.047 & 53.853 & 32.064 \\
Peak Shaft Power \(P_{\rm peak}\) [kW] & 4121.08 & 3635.42 & 1172.63 \\
Total Battery Energy \(E_{\rm total}\) [kWh] & 6259.4 & 3777.6 & 1882.1 \\
\bottomrule
\end{tabular}%
}
\end{table}

The two ATR~72\nobreakdash-600 columns in Table~\ref{tab:electric_retrofit_results} show how sensitive the sizing is to the mission. Both refer to the same type of aircraft, but the operational mission needs much less battery energy and battery mass. Part of this difference comes from its shorter range and lower take-off mass, so it should not be attributed to the flight profile alone.

From here on, the ATR~72\nobreakdash-600 is represented by its reference cruise mission and the Dornier~228 by its regional cruise mission. The FR24-derived mission is used only in the conventional and retrofit comparisons.

\subsection{Payload--Range Trade-off}

\begin{figure}[!htb]
\centering
\begin{minipage}{0.49\textwidth}
  \centering
  \includegraphics[width=\textwidth]{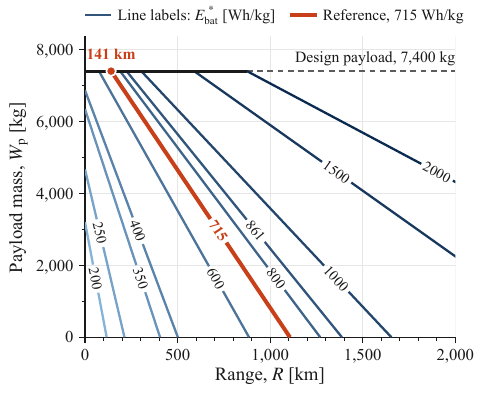}
\caption{Payload--Range Characteristics of ATR~72\nobreakdash-600 Under Varying Battery Specific Energy. The MTOM is fixed at 23,018.6~kg. The circle marks the longest range at which the design payload can be carried at 715~Wh/kg.}
\label{fig:atr72_payload_range}
\end{minipage}
\hfill
\begin{minipage}{0.49\textwidth}
  \centering
  \includegraphics[width=\textwidth]{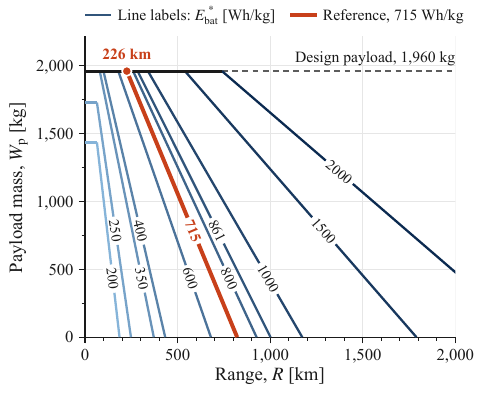}
\caption{Payload--Range Characteristics of Dornier~228 Under Varying Battery Specific Energy. The MTOM is fixed at 6,412.8~kg. The circle marks the longest range at which the design payload can be carried at 715~Wh/kg.}
\label{fig:dornier_payload_range}
\end{minipage}
\end{figure}

Figures~\ref{fig:atr72_payload_range} and~\ref{fig:dornier_payload_range} show the payload--range curves of the ATR~72\nobreakdash-600 and the Dornier~228 for different battery specific energies. The horizontal line marks the design payload, which is the most that the aircraft can carry. Each curve follows this line up to the range at which the take-off mass reaches the MTOM. Beyond that range, payload has to be given up for battery mass. At 400~Wh/kg and below, the ATR cannot carry its design payload at any range. The same holds for the Dornier at 200 and 250~Wh/kg. On ranges below about 64~km, its battery is then sized by peak power and not by energy (Eq.~(\ref{eq:battery_mass})), which limits the payload to about 1,435 and 1,728~kg.

The payload of the ATR~72\nobreakdash-600 falls quickly with range, especially at low specific energy. Because the MTOM is fixed, every additional kilogram of battery takes the place of a kilogram of payload, and the ATR needs more energy per kilometer than the smaller Dornier~228. High payload and long range are therefore hard to combine, even with optimistic batteries.

The curves of the Dornier~228 are flatter, because the aircraft needs less cruise power and loses fewer kilograms of payload for each kilometer flown. For both aircraft, payload decreases almost linearly with range once the design payload can no longer be carried.

Battery specific energy is the main limit in both cases. At 715~Wh/kg, the reference value for 2040 used in the following sections, the design payload can be carried over a cruise range of only 141~km by the ATR~72\nobreakdash-600 and 226~km by the Dornier~228, which shows the limits of a pure retrofit. Better batteries extend both payload and range.

\section{Optimum Range Analysis for Electric Aircraft}\label{sec:optimum_analysis}

The retrofit analysis kept the MTOM at its conventional value, which is not necessarily the best operating point for an electric aircraft. A conventional aircraft becomes lighter as it burns fuel, whereas an electric aircraft carries its full battery mass to the destination. A longer range therefore needs a heavier battery and leaves a smaller share of the take-off mass for payload. Between a very short range and the longest possible one, there is a range at which the combination of payload and distance is best. It is a useful guide for the design.

To find it, we maximize the payload--range product
\begin{equation}
R \cdot \frac{W_{\rm p}}{W_{TO}}.
\end{equation}
This metric gives equal importance to payload and range.

Starting from the payload fraction
\begin{equation}
\frac{W_{\rm p}}{W_{TO}} = f_p(R),
\end{equation}
the maximum is found from
\begin{equation}
\frac{d}{dR} \left( R \cdot \frac{W_{\rm p}}{W_{TO}} \right) = 0,
\end{equation}
which gives
\begin{equation}
\frac{W_{\rm p}}{W_{TO}} + R_{\rm opt} \frac{d}{dR} \left( \frac{W_{\rm p}}{W_{TO}} \right) = 0.
\end{equation}
Solving for the range gives
\begin{equation}
R_{\rm opt} = -\frac{\frac{W_{\rm p}}{W_{TO}}}{\frac{d}{dR}\left(\frac{W_{\rm p}}{W_{TO}}\right)}
\label{eq:optimal_condition}
\end{equation}

From the mass balance of the electric aircraft, the payload fraction is
\begin{equation}
\frac{W_{\rm p}}{W_{TO}} = 1 - \left( \frac{W_{\rm bat}}{W_{TO}} + \frac{W_{\rm mot}}{W_{TO}} + \frac{W_{\rm e}}{W_{TO}} \right),
\label{eq:weight_balance}
\end{equation}
where the battery mass fraction is
\begin{equation}
\frac{W_{\rm bat}}{W_{TO}} = \frac{E_{\rm nc} + E_{\rm cruise}}{E_{\rm bat}^* \cdot SOC \cdot W_{TO}}.
\end{equation}
Inserting this in Eq.~\eqref{eq:weight_balance} gives
\begin{equation}
\frac{W_{\rm p}}{W_{TO}} = 1 - \left( \frac{E_{\rm nc}}{E_{\rm bat}^* \cdot SOC \cdot W_{TO}} + \frac{W_{\rm mot}}{W_{TO}} + \frac{W_{\rm e}}{W_{TO}} + \frac{E_{\rm cruise}}{E_{\rm bat}^* \cdot SOC \cdot W_{TO}} \right),
\label{eq:payload_fraction}
\end{equation}
and the cruise energy consumption is
\begin{equation}
E_{\rm cruise} = \frac{P_{\rm cr} \cdot R}{\eta_p \cdot V_{\rm cr}}.
\end{equation}
Substituting the cruise energy in Eq.~\eqref{eq:payload_fraction} produces the linear form
\begin{equation}
\frac{W_{\rm p}}{W_{TO}} = \underbrace{1 - \frac{E_{\rm nc}}{E_{\rm bat}^* \cdot SOC \cdot W_{TO}} - \frac{W_{\rm mot}}{W_{TO}} - \frac{W_{\rm e}}{W_{TO}}}_{A} - \underbrace{\frac{P_{\rm cr}}{E_{\rm bat}^* \cdot SOC \cdot \eta_p \cdot V_{\rm cr} \cdot W_{TO}}}_{B} R = A - B R,
\end{equation}
with
\begin{equation}
A = 1 - \frac{E_{\rm nc}}{E_{\rm bat}^* \cdot SOC \cdot W_{TO}} - \frac{W_{\rm mot}}{W_{TO}} - \frac{W_{\rm e}}{W_{TO}},
\qquad
B = \frac{P_{\rm cr}}{E_{\rm bat}^* \cdot SOC \cdot \eta_p \cdot V_{\rm cr} \cdot W_{TO}}.
\end{equation}

The slope is therefore constant,
\begin{equation}
\frac{d}{dR}\left(\frac{W_{\rm p}}{W_{TO}}\right) = -B,
\end{equation}
so the payload fraction decreases linearly with range.

Inserting the linear form and its slope in Eq.~\eqref{eq:optimal_condition} gives the optimal range:
\begin{equation}
\begin{aligned}
R_{\mathrm{opt}}
&= -\frac{A-BR_{\mathrm{opt}}}{-B}
 = \frac{A-BR_{\mathrm{opt}}}{B} \Rightarrow R_{\rm opt} = \frac{A}{B}-R_{\mathrm{opt}} \\[6pt]
2R_{\mathrm{opt}}
&= \frac{A}{B}
\quad \Rightarrow \quad
R_{\mathrm{opt}}=\frac{A}{2B}.
\end{aligned}
\label{eq:optimal_range}
\end{equation}

With \(A\) and \(B\) written out, this becomes
\begin{equation}
R_{\rm opt} = \frac{W_{TO} E_{\rm bat}^* \cdot SOC \cdot \eta_p V_{\rm cr}}{2 P_{\rm cr}} \left(1 - \frac{E_{\rm nc}}{E_{\rm bat}^* \cdot SOC \cdot W_{TO}} - \frac{W_{\rm mot}}{W_{TO}} - \frac{W_{\rm e}}{W_{TO}}\right).
\end{equation}

Here \(A\) is the payload fraction that remains after the structure, the motor, and the energy used outside cruise have been accounted for, and \(B\) is the part of it that each unit of cruise range takes away. The optimal range is a compromise between the two. For a given \(A\), it scales as

\begin{equation}
R_{\rm opt} \propto \frac{E_{\rm bat}^* \cdot \eta_p \cdot V_{\rm cr}}{P_{\rm cr}/W_{TO}},
\end{equation}
so a higher battery specific energy increases the optimal range, and a higher cruise power per unit of take-off mass reduces it.

\subsection{Optimal Range Analysis and Sensitivity to Technology and Payload Parameters}

The optimal range was also calculated numerically, with the sizing framework of Section~\ref{sec:methodology}. For each cruise range \(R\) and battery specific energy \(E_{\rm bat}^*\), the aircraft was resized until the MTOM converged. The aerodynamic characteristics, payload, structural empty-mass fraction, mission assumptions, and motor technology were held constant. The resulting payload fraction \(\left(W_{\rm p}/W_{TO}\right)\) was used to calculate
\begin{equation}
R\left(\frac{W_{\rm p}}{W_{TO}}\right),
\end{equation}
which measures the transport effectiveness of the aircraft. Repeating this for many ranges and battery levels gives the curves in Figure~\ref{fig:atr_optimal_rpr} for the ATR~72\nobreakdash-600 and Figure~\ref{fig:dornier_optimal_rpr} for the Dornier~228. Each curve has a clear maximum, as expected from Eq.~\eqref{eq:optimal_range}.

The battery specific energy was varied from 400~Wh/kg to 1500~Wh/kg. The specific power \(P_{\rm bat}^*\) was varied with it, so that the discharge rate stayed at 4C. A discharge rate of \(C\) empties the battery in \(1/C\) hours, and the two quantities are therefore related by
\begin{equation}
P_{\rm bat}^* = C \times E_{\rm bat}^*,
\end{equation}
with \(E_{\rm bat}^*\) in kWh/kg and \(P_{\rm bat}^*\) in kW/kg. For \(C=4\) this becomes
\begin{equation}
P_{\rm bat}^* = 4E_{\rm bat}^*.
\end{equation}

The specific power is thus 1.6~kW/kg at 400~Wh/kg and 6~kW/kg at 1500~Wh/kg~\cite{finger2022cross}.

Tiede et al.~\cite{tiede2022battery} project pack-level specific energies of 321, 510, and 715~Wh/kg for the year 2040 in their conservative, nominal, and aggressive cases. We use the highest of these, \(E_{\rm bat}^*=715~\mathrm{Wh/kg}\), as the reference value in the rest of this work. The results therefore show what may be possible if battery technology develops well, not what should be expected.

With a better battery, the peak of the curve moves to a longer range and also becomes higher, so both the optimal range and the transport effectiveness improve.

At the reference value of 715~Wh/kg, the optimal cruise range is approximately 549~km for the ATR~72\nobreakdash-600 and 404~km for the Dornier~228. These are the points marked in Figures~\ref{fig:atr_optimal_rpr} and~\ref{fig:dornier_optimal_rpr}, and both lie within the short-haul regional category.

We also checked the influence of payload and of battery specific power. When only the payload was changed, the curves overlapped almost completely. Payload and MTOM grow in proportion, so the payload fraction \((W_{\rm p}/W_{TO})\), and with it the optimal range, stays nearly the same.

When only \(P_{\rm bat}^*\) was changed and \(E_{\rm bat}^*\) was held constant, the shape of the curves and the optimal range hardly changed either. The optimal range is thus governed mainly by the specific energy of the battery and the energy needed for the mission. Specific power matters for the power limit and for the sizing of the propulsion system, but has little influence on the optimal range.

\subsection{Comparative Behavior: ATR~72-600 vs Dornier~228 Aircraft}

\begin{figure}[!htb]
\centering
\begin{minipage}{0.49\textwidth}
\centering
\includegraphics[width=\textwidth]{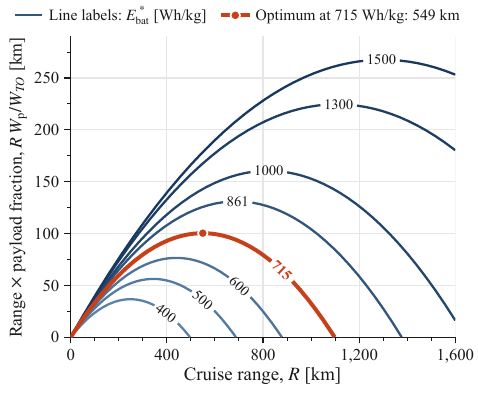}
\caption{Optimal Payload--Range Product Variation with Range for the ATR~72\nobreakdash-600 under Varying Battery Specific Energy. The circle marks the optimum at 715~Wh/kg. Where a curve reaches zero, no aircraft can be sized.}
\label{fig:atr_optimal_rpr}
\end{minipage}
\hfill
\begin{minipage}{0.49\textwidth}
\centering
\includegraphics[width=\textwidth]{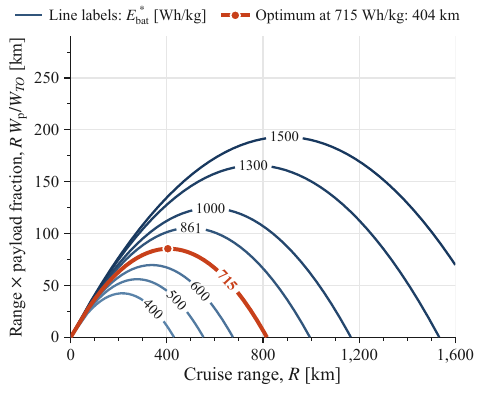}
\caption{Optimal Payload--Range Product Variation with Range for the Dornier~228 under Varying Battery Specific Energy. The circle marks the optimum at 715~Wh/kg. Where a curve reaches zero, no aircraft can be sized.}
\label{fig:dornier_optimal_rpr}
\end{minipage}
\end{figure}

Figures~\ref{fig:atr_optimal_rpr} and~\ref{fig:dornier_optimal_rpr} use the same scale, so the two aircraft can be compared directly.

For the ATR~72\nobreakdash-600, the curves broaden and shift toward longer ranges as battery specific energy increases. Both the optimal range and the maximum product grow strongly with better batteries. At 715~Wh/kg, the product at the optimum is approximately 100~km.

The curves of the Dornier~228 lie closer together. Its optimal range also increases with specific energy, but by less, and at the same specific energy it is always shorter than that of the ATR~72\nobreakdash-600. At 715~Wh/kg, the product is approximately 85~km.

The ATR~72\nobreakdash-600 has the longer optimal range mainly because it cruises more efficiently. With the data in Section~\ref{sec:conventional} and the Appendix, its lift-to-drag ratio at the cruise speed is about 17, against 12 for the Dornier~228. The maximum values are closer (about 17 and 16), but the Dornier cruises well above its best lift-to-drag speed. It also needs much more battery energy and installed power. The Dornier needs far less of both, but it carries about a quarter of the payload over a shorter distance.

For the design of electric aircraft, this means that the range should be chosen near the optimum and not at the longest distance that can be reached. Much longer ranges require disproportionately large batteries, which reduce the payload fraction.

With climb and descent included, the optimal cruise ranges correspond to single-leg mission distances of approximately 758~km for the ATR~72\nobreakdash-600 and 477~km for the Dornier~228. These are the distances compared with the Indian route network in Section~\ref{sec:Network_feasibility}. Before that, the next section resizes both aircraft at their optimal ranges, without holding the MTOM at the conventional value, so that the mass increase caused by the battery becomes visible.

\section{Electric Aircraft Resizing at Optimal Range with Projected 2040 Technology}\label{sec:resizing_at_optimal_range}

A retrofit is useful for judging what could be done with an existing aircraft, but with a fixed MTOM it does not show the full effect of electric propulsion on the design. The battery, the propulsion system, and the mission energy depend on one another, and together they change how the mass of the aircraft is distributed~\cite{adugyamfi2022}. In this section, the MTOM is therefore allowed to vary, and both aircraft are resized at the optimal ranges found in Section~\ref{sec:optimum_analysis}. The results are new and much heavier aircraft, not modified versions of the existing ones.

\begin{table}[!htb]
\centering
\caption{Electric Propulsion Technology Assumptions Based on Aggressive Projections for 2040~\cite{tiede2022battery,pastra2022specific}}
\label{tab:advanced_technology}
\begin{tabular}{lc}
\toprule
\textbf{Parameter} & \textbf{Value} \\
\midrule
Battery specific energy \(E_{\rm bat}^*\) [Wh/kg] & 715 \\
Battery specific power \(P_{\rm bat}^*\) [kW/kg] & 2.86 \\
Motor specific power \(P_{\rm mot}^*\) [kW/kg] & 33 \\
Battery energy kept in reserve & 20\% \\
\bottomrule
\end{tabular}
\end{table}

Table~\ref{tab:advanced_technology} lists the technology assumptions. The battery specific energy and the motor specific power are the aggressive 2040 projections of Tiede et al.~\cite{tiede2022battery} and Pastra et al.~\cite{pastra2022specific}, respectively, and the battery specific power follows from the 4C discharge rate. Table~\ref{tab:resized_advanced_results} gives the resized aircraft.

\begin{table}[!htb]
\centering
\caption{Resized Electric Aircraft Characteristics at Optimal Range with Projected 2040 Technology}
\label{tab:resized_advanced_results}
\small
\begin{tabular}{lcc}
\toprule
\textbf{Parameter} & \makecell{\textbf{ATR~72\nobreakdash-600\nobreakdash-E}\\\textbf{Reference Cruise Mission}} & \makecell{\textbf{Dornier~228\nobreakdash-E}\\\textbf{Regional Cruise Mission}} \\
\midrule
MTOM \(W_{TO}\) [kg] & 40489.55 & 9276.74 \\
Cruise Range \(R_{\rm cruise}\) [km] & 549 & 404 \\
Payload mass [kg] & 7400 & 1960 \\
Battery mass [kg] & 11005.53 & 2209.51 \\
Motor mass [kg] & 219.67 & 51.40 \\
Structural empty mass [kg] & 21864.36 & 5055.82 \\
Wing Area [m\(^2\)] & 107.381 & 46.384 \\
Peak Shaft Power \(P_{\rm peak}\) [kW] & 7248.95 & 1696.33 \\
Total Battery Energy \(E_{\rm total}\) [kWh] & 7869.0 & 1579.8 \\
\bottomrule
\end{tabular}
\end{table}

Compared with the conventional aircraft in Section~\ref{sec:conventional}, the MTOM rises by approximately 76\% for the ATR~72\nobreakdash-600 and 45\% for the Dornier~228. The battery makes up 27.2\% of the MTOM of the ATR and 23.8\% of that of the Dornier. The share is larger for the ATR mainly because it climbs higher. About one third of its battery energy goes into take-off and climb to 7620~m, compared with little more than a tenth for the Dornier, which cruises at 3000~m. Even with optimistic technology, the battery remains one of the heaviest parts of both aircraft.

The distance that each aircraft can fly is the sum of climb, cruise, and descent. The climb distance follows from the nominal climb conditions, and the descent distance from a standard \(3^\circ\) descent angle, which is common in commuter operations. The total flight distances in Table~\ref{tab:one_stop_mission_distance} are used in the next section for the route-level analysis.

\begin{table}[!htb]
\centering
\caption{Single-Leg Mission Distances for the Resized Electric Aircraft}
\label{tab:one_stop_mission_distance}
\resizebox{\textwidth}{!}{%
\begin{tabular}{lcccc}
\toprule
\textbf{Aircraft} & \textbf{Climb Range [km]} & \textbf{Cruise Range [km]} & \textbf{Descent Range [km]} & \textbf{Total Flight Distance [km]} \\
\midrule
Dornier~228\nobreakdash-E & 15.5 & 404 & 57.5 & 477 \\
ATR~72\nobreakdash-600\nobreakdash-E & 63.5 & 549 & 145.5 & 758 \\
\bottomrule
\end{tabular}%
}
\end{table}

\begin{figure}[!htb]
\centering
\begin{minipage}{0.49\textwidth}
  \centering
  \includegraphics[width=\textwidth]{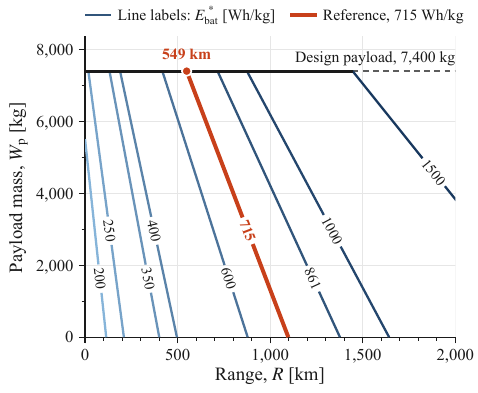}
\caption{Payload--Range Characteristics of Resized ATR~72\nobreakdash-600\nobreakdash-E at Optimal Range with Projected 2040 Motor Technology. The MTOM is fixed at 40,489.6~kg. The circle marks the longest range at which the design payload can be carried at 715~Wh/kg.}
\label{fig:atr_resized_advanced}
\end{minipage}
\hfill
\begin{minipage}{0.49\textwidth}
  \centering
\includegraphics[width=\textwidth]{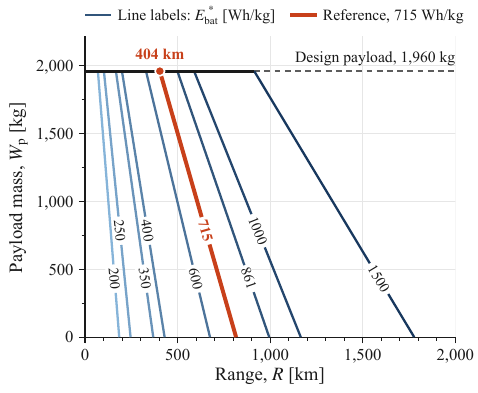}
\caption{Payload--Range Characteristics of Resized Dornier~228\nobreakdash-E at Optimal Range with Projected 2040 Motor Technology. The MTOM is fixed at 9,276.7~kg. The circle marks the longest range at which the design payload can be carried at 715~Wh/kg.}
\label{fig:dornier_resized_advanced}
\end{minipage}
\end{figure}

Figures~\ref{fig:atr_resized_advanced} and~\ref{fig:dornier_resized_advanced} show the payload--range curves of the resized aircraft. As in the retrofit case, the payload stays at its design value up to a certain range and then decreases almost linearly, because additional range requires additional battery mass.

At 715~Wh/kg, the resized ATR~72\nobreakdash-600 loses approximately 13.5~kg of payload for every additional kilometer, and the resized Dornier~228 approximately 4.8~kg. The ATR loses more because it is larger and needs more cruise power, and its curves are steeper at every battery level. Relative to the design payload, the order is reversed: the loss is about 0.24\% per kilometer for the Dornier, against 0.18\% for the ATR.

At the assumed technology level, the two aircraft are therefore best suited to cruise ranges of approximately 400--550~km. The next section compares the corresponding flight distances, approximately 477~km for the Dornier~228 and 758~km for the ATR~72\nobreakdash-600, with the Indian route network.

\section{Network Electrification Feasibility Analysis for Indian Short-Haul Operations}\label{sec:Network_feasibility}

Whether electric aircraft can be used depends on the network as well as on the aircraft~\cite{hoogreef2023coupled}. This section therefore compares the two resized aircraft with the Indian domestic network.

The comparison uses two years of public data, from April 2024 to March 2026. Passenger totals for each airport come from the Airports Authority of India (AAI)~\cite{aai2026}, and traffic between city pairs from the Directorate General of Civil Aviation (DGCA)~\cite{dgca2026_citypair,vonter2026_indiaaviation}. Adding up the monthly files gives a domestic network of 971 routes. Route distances were calculated from airport coordinates.

\subsection{Indian Domestic Network Characteristics}

\begin{figure}[!htb]
\centering
\begin{minipage}{0.49\textwidth}
  \centering
 \includegraphics[width=\textwidth]{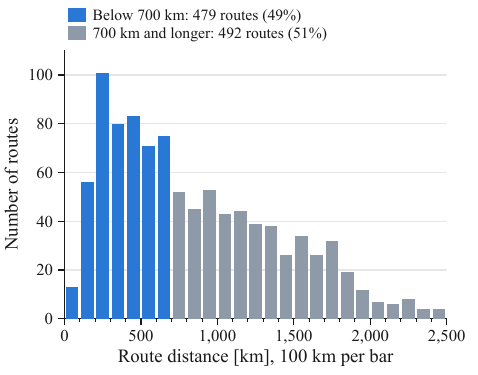}
\caption{Distribution of Domestic Routes with respect to Route Distance}
\label{fig:route_distance_routes}
\end{minipage}
\hfill
\begin{minipage}{0.49\textwidth}
  \centering
  \centering
\includegraphics[width=\textwidth]{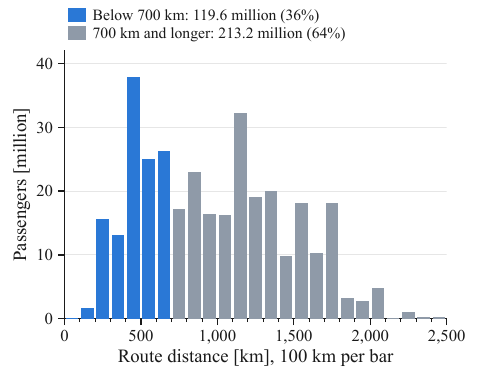}
\caption{Distribution of Aggregated Domestic Passenger Traffic (April 2024--March 2026) with respect to Route Distance}
\label{fig:route_distance_passengers}
\end{minipage}
\end{figure}

Figures~\ref{fig:route_distance_routes} and~\ref{fig:route_distance_passengers} show how routes and passengers are spread over distance. About half of the routes are shorter than 700~km, while the passengers are spread over a wider range of distances.

Table~\ref{tab:distance_band_distribution} groups the same data into distance bands. Routes below 700~km make up 49\% of the network and carry 36\% of the passengers. The 400--700~km band alone carries 26.8\%, the largest share of the bands in the table, while routes longer than 1000~km together carry about 47\%.

\begin{table}[!htb]
\centering
\caption{Distance-Band Distribution of Indian Domestic Routes and Aggregated Passenger Traffic (April 2024--March 2026)}
\label{tab:distance_band_distribution}
\small
\resizebox{\textwidth}{!}{%
\begin{tabular}{lcccc}
\toprule
\textbf{Distance Band (km)} & \textbf{No. of Routes} & \textbf{Route Share (\%)} & \textbf{Total Passenger Traffic (M)} & \textbf{Passenger Share (\%)} \\
\midrule
0--400     & 250 & 25.7 & 30.49 & 9.2 \\
400--700   & 229 & 23.6 & 89.12 & 26.8 \\
700--1000  & 150 & 15.4 & 56.61 & 17.0 \\
1000--1300 & 126 & 13.0 & 67.54 & 20.3 \\
1300--1600 & 98 & 10.1 & 48.10 & 14.5 \\
1600--2500 & 118 & 12.2 & 40.95 & 12.3 \\
\bottomrule
\end{tabular}%
}
\end{table}

The ATR~72\nobreakdash-600\nobreakdash-E, with a flight distance of 758~km, could cover all routes below 700~km with its design payload. The Dornier~228\nobreakdash-E, with 477~km, covers the 0--400~km band but only the lower part of the 400--700~km band. Long trunk routes remain out of range for fully electric aircraft at the assumed technology level.

\subsection{Passenger-Weighted Airport Clustering and Operational Hubs}

Distance alone does not show where in the country electric aircraft could be used. The location of the airports and their traffic also matter. Grouping the airports by their coordinates alone would give compact regions, but it would treat all airports as equal. Hubs such as Delhi, Mumbai, Bengaluru, and Kolkata handle far more passengers than the others and have a much stronger influence on domestic connections. We therefore used a clustering that is weighted by passengers. The airport coordinates were taken from OurAirports~\cite{ourairports}.

\begin{figure}[!htb]
\centering
\includegraphics[width=0.8\textwidth]{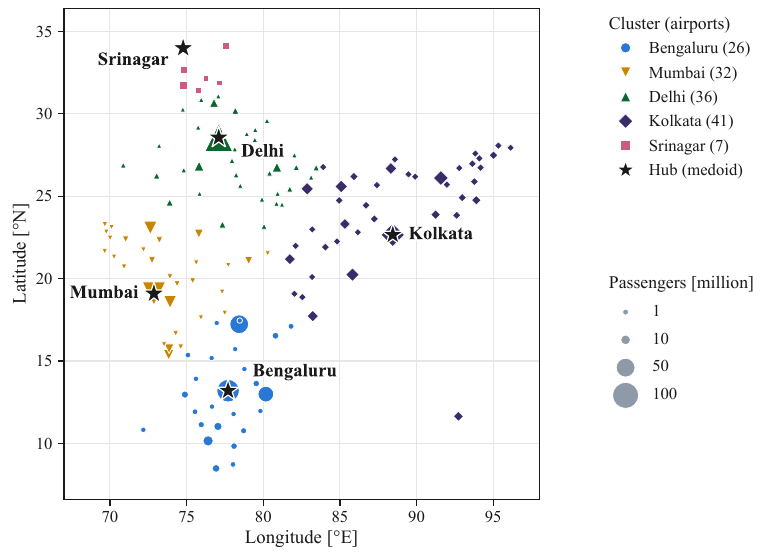}
\caption{Passenger-Weighted K-Medoids Clustering of the Indian Airport Network. Marker size shows domestic passengers from April 2024 to March 2026.}
\label{fig:cluster_map_weighted}
\end{figure}

The airports were grouped with a k-medoids algorithm, using their coordinates and the passenger traffic from the AAI data. The number of clusters was set to five. The center of a cluster, its medoid, is the airport with the lowest passenger-weighted cost
\begin{equation}
J(m) = \sum_i w_i \times d(i,m)
\end{equation}
where the sum runs over the airports of the cluster, \(d(i,m)\) is the distance between airport \(i\) and medoid \(m\), and \(w_i\) is the passenger weight
\begin{equation}
w_i = \frac{\text{Total Passengers}_i}{\text{mean(Total Passengers)}}.
\end{equation}

Here, \(\text{Total Passengers}_i\) is the domestic passenger traffic of airport \(i\) from April 2024 to March 2026, and \(\text{mean(Total Passengers)}\) is the average over all airports in the dataset. Airports with more traffic therefore pull the cluster centers toward them.

The dataset contains 142 airports with a total of approximately 674 million passengers, or approximately 4.7 million per airport. This is about twice the number of passengers in Table~\ref{tab:distance_band_distribution}, because the airport data count each passenger at departure and again at arrival.

\begin{figure}[!htb]
\centering
\includegraphics[width=1\textwidth]{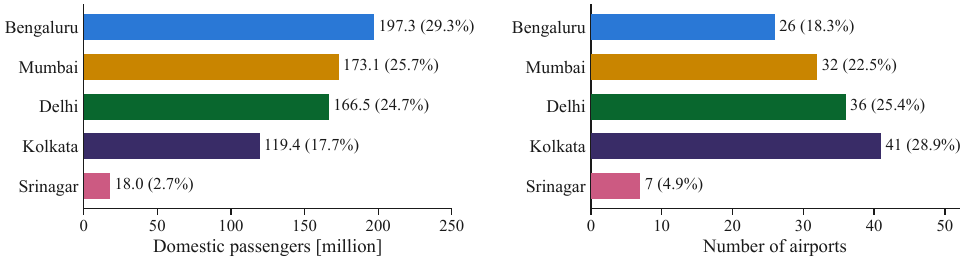}
\caption{Aggregate Domestic Passenger Traffic (April 2024--March 2026) and Airport Distribution Across Operational Clusters}
\label{fig:cluster_pax_summary}
\end{figure}

Figure~\ref{fig:cluster_map_weighted} shows the five clusters, which are centered on Delhi, Mumbai, Bengaluru, Kolkata, and Srinagar.

Figure~\ref{fig:cluster_pax_summary} compares their passenger traffic and number of airports. The Bengaluru cluster accounts for approximately 197.3 million passengers (29.3\% of the total), and the Delhi and Mumbai clusters together for about 50\%. The Kolkata cluster contains the most airports, with 41 (28.9\% of the network).

The clusters around Bengaluru, Mumbai, and Delhi thus carry about 80\% of the traffic. Several of the hubs, particularly in southern and western India, are surrounded by closely spaced airports, which makes them a suitable basis for the route-level analysis that follows.

\subsection{Route-Level Electrification Feasibility}

The range limits of the two electric aircraft can now be compared with the existing routes in the DGCA data. Three categories were defined from payload and mission distance, as summarized in Table~\ref{tab:feasibility_criteria}. The word feasible refers here only to range and payload.

\begin{table}[!htb]
\centering
\caption{Operational Feasibility Classification Criteria for Electric Aircraft}
\label{tab:feasibility_criteria}
\small
\begin{tabular}{lccc}
\toprule
\textbf{Aircraft} & \textbf{Fully Feasible} & \textbf{Marginally Feasible} & \textbf{Infeasible} \\
\midrule
Dornier~228\nobreakdash-E     & $\leq$ 477 km & 477--683 km & $>$ 683 km \\
ATR~72\nobreakdash-600\nobreakdash-E  & $\leq$ 758 km & 758--1035 km & $>$ 1035 km \\
\bottomrule
\end{tabular}
\end{table}

A route is \textit{fully feasible} if it is no longer than the flight distance at the optimum range, so that the aircraft can carry its design payload. It is \textit{marginally feasible} if it is longer but the aircraft can still carry at least 50\% of the design payload. Such a route can be flown, but with a significant payload penalty. Beyond this limit more than half of the payload would be lost, and the route is classified as \textit{infeasible}. At 715~Wh/kg, the limit for full feasibility is approximately 477~km for the Dornier~228 and 758~km for the ATR~72\nobreakdash-600, and the limit for marginal feasibility approximately 683~km and 1035~km.

\begin{figure}[!htb]
\centering
\begin{minipage}{0.49\textwidth}
  \centering
  \includegraphics[width=\textwidth]{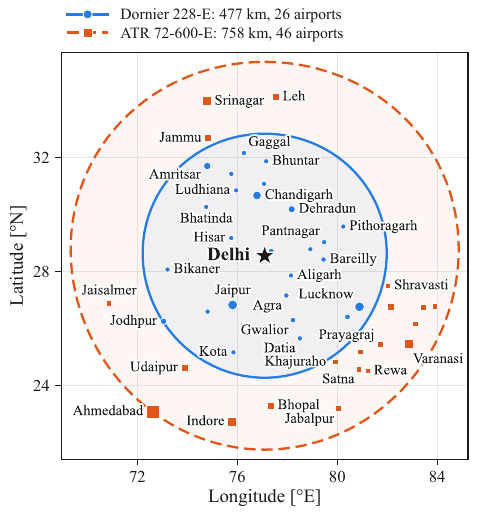}
\caption{Operational Feasibility Envelope for the Delhi Hub. Marker size shows passenger traffic.}
\label{fig:delhi_feasibility}
\end{minipage}
\hfill
\begin{minipage}{0.49\textwidth}
  \centering
\includegraphics[width=\textwidth]{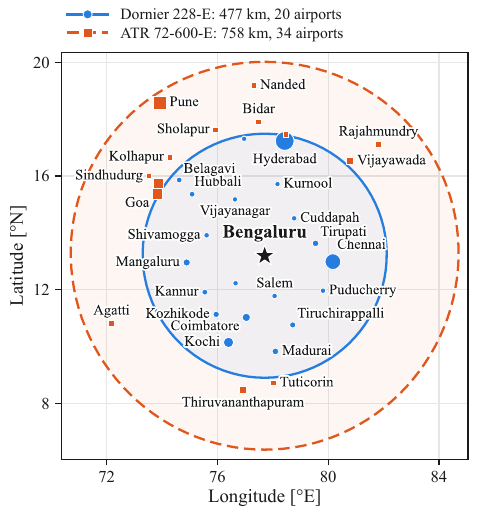}
\caption{Operational Feasibility Envelope for the Bengaluru Hub. Marker size shows passenger traffic.}
\label{fig:bengaluru_feasibility}
\end{minipage}
\end{figure}

To illustrate these limits, we counted the airports within range of two of the hubs, Delhi and Bengaluru. Figures~\ref{fig:delhi_feasibility} and~\ref{fig:bengaluru_feasibility} show the result for the two aircraft. Some airport names are left out of the figures to keep them readable.

Delhi is the largest domestic hub in India, with approximately 57.43 million domestic passengers annually. The electric Dornier~228 can reach 26 airports from there, including Jaipur (5.28 million passengers/year), Lucknow (5.09 million), Chandigarh (3.85 million), and Amritsar (2.17 million). The larger ATR~72\nobreakdash-600 raises the number to 46 and adds more distant destinations such as Ahmedabad (11.30 million), Varanasi (4.05 million), Indore (3.94 million), Srinagar (3.91 million), Jammu, Leh, and several airports in central India.

From Bengaluru, which handles approximately 36.64 million domestic passengers annually, the two aircraft cover much of the dense short-haul network of southern India. The Dornier~228 can reach 20 airports, including Hyderabad (24.73 million passengers/year), Chennai (16.72 million), Kochi (5.94 million), Coimbatore (3.06 million), Mangaluru (1.75 million), and Madurai (1.18 million). The ATR~72\nobreakdash-600 reaches 34, among them Pune (10.44 million) and Goa (6.47 million).

Regional routes and long trunk routes thus give very different results. Appendix Table~\ref{tab:top_routes_feasibility} applies the limits to the ten busiest domestic routes below 1200~km. Delhi--Mumbai, the busiest of all, is out of range of both aircraft. The ATR~72\nobreakdash-600 could fly six of the ten routes with its design payload, and the Dornier~228 three. Range is not the only concern on these routes, however. Airlines fly them mostly with much larger jets, and an aircraft with fewer than 80 seats is better suited to thinner regional routes. Southern and western India have closely spaced airports and many short routes, which suits the range of the two aircraft, although the regions were not compared quantitatively.

\section{Conclusions}\label{sec:conclusion}

This study combined operational flight data, aircraft sizing, and network data to examine how far fully electric regional aircraft could serve Indian short-haul routes. Approximately 800 FlightRadar24 ADS-B records of Indian regional flights were used to model climb, cruise, descent, cruise altitude, and rate of climb, and to build an operational mission for the ATR~72\nobreakdash-600. The energy-based sizing framework was applied to the ATR and the Dornier~228. Under the same assumptions, it reproduced published results for an electric Dornier to within 0.2\%.

The choice of mission has a clear influence on the sizing. Compared with the reference mission, the FR24-based mission of the ATR~72\nobreakdash-600 needed much less energy and gave a lighter aircraft, largely because the range is shorter.

At a battery specific energy of 715~Wh/kg, an aggressive projection for 2040, the optimal cruise range is approximately 549~km for the ATR~72\nobreakdash-600 and 404~km for the Dornier~228. Resizing the aircraft at these ranges increases the MTOM by approximately 76\% and 45\%, respectively. Battery mass thus remains the main limitation of fully electric aircraft, even with optimistic technology.

With climb and descent included, the resized aircraft can fly approximately 758~km and 477~km. About 46 and 26 airports lie within these distances of Delhi, and about 34 and 20 within these distances of Bengaluru. Routes shorter than 700~km make up 49\% of Indian domestic routes and carry 36\% of the passengers, which suggests that regional services are the most suitable starting point for electric aircraft in India. The busiest trunk routes, such as Delhi--Mumbai, remain out of range.

Future work should model the reserve segments explicitly, size the electric aircraft for the ADS-B missions, and include runway and charging constraints at individual airports. The same approach can be applied to other regions where flight and passenger data are available.

\section*{Statements and Declarations}

\noindent\textbf{Competing interests.} The authors declare that they have no competing interests.

\noindent\textbf{Funding.} The authors received no specific funding for this work.

\noindent\textbf{Data availability.} The flight data analyzed in this study were obtained from FlightRadar24 and cannot be redistributed by the authors because of third-party restrictions. The airport passenger statistics and domestic route traffic data are publicly available from the Airports Authority of India (AAI) and the Directorate General of Civil Aviation (DGCA), respectively. Airport coordinates are available from the OurAirports database.

\noindent\textbf{Code availability.} The computational codes developed for this study are available from the corresponding author upon reasonable request.

\noindent\textbf{Author contributions.} Santhosh Kumar: Conceptualization, Methodology, Software, Data curation, Formal analysis, Validation, Visualization, Writing---original draft. Avijit Chatterjee and Hemendra Arya: Conceptualization, Methodology, Supervision, Writing---review and editing.

\clearpage
\appendix
\renewcommand{\theHtable}{A.\arabic{table}}

\renewcommand{\thetable}{A.\arabic{table}}
\renewcommand{\thefigure}{A.\arabic{figure}}
\setcounter{table}{0}
\setcounter{figure}{0}

\section*{Appendix}

\begin{table}[!htb]
\centering
\caption{Aerodynamic Parameters for the Dornier~228~\cite{finger2022cross}}
\label{tab:aerodynamic_parameters_dornier_228}
\begin{tabular}{lccc}
\toprule
\textbf{Parameter} & \textbf{Clean} & \textbf{Take-off} & \textbf{Landing} \\
\midrule
\(C_{D_0}\) & 0.0235 & 0.033 & 0.047 \\
\(C_{L_{\rm max}}\) & 1.7 & 1.9 & 2.69 \\
Oswald efficiency \(e\) & 0.8488 & 0.8 & 0.7238 \\
\bottomrule
\end{tabular}
\end{table}

\begin{table}[!htb]
\centering
\caption{Mission and Performance Requirements for the Dornier~228~\cite{ruag2015dornier}}
\label{tab:mission_requirements_dornier_228}
\begin{tabular}{ll ll}
\toprule
\textbf{Parameter} & \textbf{Value} & \textbf{Parameter} & \textbf{Value} \\
\midrule
Take-off field length \(S_{TO}\) [m] & 793 & Cruise speed \(V_{\rm cr}\) [m/s] & 115 \\
Stall speed \(V_S\) [m/s] & 34.5 & Cruise altitude \(H_{\rm cruise}\) [m] & 3000 \\
Aspect ratio (AR) & 9 & Rate of climb (ROC) [m/s] & 8 \\
Cruise Range \(R_{\rm cruise}\) [km] & 396 & Structural empty mass fraction \(f_{\rm empty}\) & 0.545 \\
Payload mass [kg] & 1960 & SFC [lb/hp-hr] (constant -- all segments) & 0.534 \\
\bottomrule
\end{tabular}
\end{table}

\begin{table}[!htb]
\centering
\caption{Assumed Aircraft Properties for Mission Segments (Dornier~228)~\cite{finger2022cross}}
\label{tab:mission_segment_properties_dornier_228}
\begin{tabular}{lccc}
\toprule
\textbf{Segment} & \textbf{Throttle [-]} & \textbf{Propulsive efficiency \(\eta_p\) [-]} & \textbf{Velocity [m/s]} \\
\midrule
Take-off & 1.0 & 0.7 & \(1.2V_S\) \\
Climb & 0.9 & 0.7 & \(1.2V_S\) \\
Cruise & 0.9 & 0.8 & 115 \\
Descent & 0.05 & 0.65 & \(1.3V_S\) \\
\bottomrule
\end{tabular}
\end{table}

\begin{table}[!htb]
\centering
\caption{Top 10 Highest-Passenger-Traffic Indian Domestic Routes Below 1200 km and Their Electrification Feasibility}
\label{tab:top_routes_feasibility}
\small
\resizebox{\textwidth}{!}{%
\begin{tabular}{lrrrr}
\toprule
\textbf{Route} & \textbf{Distance (km)} & \shortstack[r]{\textbf{Total Passenger Traffic,}\\\textbf{April 2024--March 2026 (Millions)}} & \textbf{Dornier~228\nobreakdash-E} & \textbf{ATR~72\nobreakdash-600\nobreakdash-E} \\
\midrule
DEL--BOM & 1136.8 & 13.48 M & Infeasible & Infeasible \\
BLR--BOM & 834.2  & 8.13 M  & Infeasible & Marginally Feasible \\
DEL--PNQ & 1155.1 & 5.75 M  & Infeasible & Infeasible \\
AMD--DEL & 755.1  & 4.91 M  & Infeasible & Fully Feasible \\
GOI--BOM & 424.8  & 4.85 M  & Fully Feasible & Fully Feasible \\
BLR--HYD & 455.2  & 4.63 M  & Fully Feasible & Fully Feasible \\
HYD--BOM & 622.8  & 4.55 M  & Marginally Feasible & Fully Feasible \\
MAA--BOM & 1033.4 & 4.27 M  & Infeasible & Marginally Feasible \\
AMD--BOM & 444.2  & 4.06 M  & Fully Feasible & Fully Feasible \\
DEL--SXR & 642.9  & 4.04 M  & Marginally Feasible & Fully Feasible \\
\bottomrule
\end{tabular}%
}
\vspace{2mm}
{\footnotesize Note: Total domestic routes analyzed: 971. Routes less than 1200 km: 716.}
\end{table}

\clearpage
\begingroup
\raggedright\small
\bibliographystyle{unsrtnat}
\bibliography{references}
\endgroup

\end{document}